\documentclass[aps,prl,reprint,groupedaddress,longbibliography,floatfix]{revtex4-2}
\usepackage{amsmath,amssymb,amsthm,mathtools}
\usepackage{bm,graphicx}
\usepackage{xcolor,etoolbox}
\usepackage[colorlinks=true,citecolor=blue,linkcolor=blue,urlcolor=blue]{hyperref}
\usepackage{bookmark}

\newcommand{\Eform}{E_{\mathrm F}}
\newcommand{\eofrev}[1]{{#1}}

\theoremstyle{definition}
\newtheorem{theorem}{Theorem}
\newtheorem{lemma}{Lemma}

\newif\ifdarkmode
\darkmodefalse

\definecolor{darkbg}{HTML}{1E1E1E}
\definecolor{darkfg}{HTML}{D4D4D4}
\definecolor{darklink}{HTML}{8AB4F8}
\newcommand{\eofnewcolor}{%
  \readingcolor
}
\newcommand{\eofnew}[1]{{\eofnewcolor #1}}
\newcommand{\eofuniformexponent}{2}
\newcommand{\readingcolor}{%
  \ifdarkmode\color{darkfg}\else\color{black}\fi
}
\AddToHook{shipout/background}{%
  \ifdarkmode
    \put(0,-\paperheight){\color{darkbg}\rule{\paperwidth}{\paperheight}}%
  \fi
}
\makeatletter
\AtBeginDocument{%
  \ifdarkmode
    \hypersetup{linkcolor=darklink,citecolor=darklink,urlcolor=darklink}%
  \else
    \pagecolor{white}%
    \hypersetup{linkcolor=blue,citecolor=blue,urlcolor=blue}%
  \fi
  \readingcolor
  \global\let\default@color\current@color
}
\pretocmd{\titleblock@produce}{\readingcolor}
  {}{\PackageError{darkmode}{Title patch failed}{}}
\apptocmd{\frontmatter@abstract}{\readingcolor}
  {}{\PackageError{darkmode}{Abstract patch failed}{}}
\makeatother

\AtBeginEnvironment{thebibliography}{\interlinepenalty=10000\relax}

\newcommand{\eofReadingBibitem}[2][]{%
  \readingcolor
  \eofOriginalBibitem[#1]{#2}%
}
\AtBeginEnvironment{thebibliography}{%
  \let\eofOriginalBibitem\bibitem
  \let\bibitem\eofReadingBibitem
}

\begin{document}
\title{Revealing Entanglement Across Multiqubit Bipartitions with Two-Qubit Measurements}
\author{Dong-Dong Dong}
\author{Tariq Aziz}
\author{Xue-Ke Song}
\author{Liu Ye}
\author{Dong Wang}
\email{dwang@ahu.edu.cn}
\affiliation{State Key Laboratory of Opto-Electronic Information Acquisition and Protection Technology, School of Materials Science and Engineering, and School of Physics,
Anhui University, Hefei 230601,  China}
\date{November 18, 2026}

\begin{abstract}
\eofnew{For arbitrary multiqubit pure and mixed states across any
bipartition, we determine the sharp upper bound on the sum of the
$\alpha$th powers of cross-cut two-qubit entanglement of formation (EOF)
at fixed global EOF for every $\alpha\ge\eofuniformexponent$.
For four-qubit pure states across a balanced cut, the same boundary
holds down to the optimal exponent $\alpha_{\mathrm W}\simeq1.3608$.
We prove that the same exponent is optimal for single-qubit EOF monogamy.
For mixed states, we obtain a sharp lower bound on global EOF for arbitrary
system size and a separate four-qubit bound at $\alpha_{\mathrm W}$.
Both bounds can be evaluated from local measurements on cross-cut qubit
pairs without full-state tomography. \eofnew{The same measurements
also give a lower bound on entanglement cost and can certify
the entanglement dimension.}}
\end{abstract}
\maketitle
\readingcolor
\raggedbottom

\label{sec:introduction}
\begingroup
\readingcolor

{\emph{Introduction}---Entanglement monogamy expresses restrictions on how entanglement can
be shared among several subsystems~\cite{Horodecki2009,PlenioVirmani2007}.
A foundational quantitative result is the Coffman--Kundu--Wootters
(CKW) inequality: for three qubits, the sum of the squared concurrences
of one qubit with each of the other two cannot exceed its squared
concurrence with their joint subsystem~\cite{CoffmanKunduWootters2000}.
Osborne and Verstraete extended this inequality to an arbitrary number
of qubits~\cite{OsborneVerstraete2006}. Related developments established
monogamy relations for squared entanglement of formation (EOF) and
its hierarchical variants~\cite{BaiXuWang2014,deOliveira2014,BaiHierarchical2014},
EOF powers $\alpha\ge\sqrt2$~\cite{PhysRevA.90.024304}, squared
negativity for pure three-qubit states~\cite{OuFan2007}, and
negativity powers $\alpha\ge2$ for multiqubit pure states~\cite{LuoLi2015}.
In the CKW inequality and its multiqubit extension, a single qubit is
the focal subsystem: its entanglement with the rest constrains the
pairwise entanglement it can share with individual partners.
\eofnew{For such a cut, Bai \textit{et al.}~\cite{BaiXuWang2014} obtained
a computable lower bound on the EOF from two-qubit reductions.}

This focal-qubit formulation motivates a different question when both
sides of a bipartition contain several qubits. At fixed entanglement
between two such subsystems, how large can the sum of pairwise
entanglement across the cut be, and which states attain this limit?
Related sharing constraints for composite subsystems have been
obtained for special multipartite state families. These include
squared-negativity monogamy relations for GHZ- and $W$-type states
with rank-two block reductions~\cite{Man2010}, as well as
R\'enyi-$\alpha$~\cite{Liang2020} and unified-$(q,s)$~\cite{LiXieZhangFan2024}
monogamy and polygamy relations for generalized $W$-class states
and their reductions under arbitrary partitions.
Since each multiqubit subsystem can be regarded as a single higher-dimensional party, it is natural to consider monogamy relations in arbitrary dimensions. Koashi and Winter established
monogamy relations in arbitrary dimensions for one-way distillable
entanglement and squashed entanglement~\cite{KoashiWinter2004}.
Iterating squashed-entanglement monogamy yields the
relation considered by Cornelio and de Oliveira for the sum over all
four cross pairs of a two-versus-two cut~\cite{CornelioDeOliveira2010}.
Evaluating these measures for general mixed states involves optimization
over asymptotic distillation protocols and state extensions, respectively.
The formulation of monogamy without inequalities implies power-law
monogamy for continuous entanglement measures at fixed finite dimension,
although the optimal exponents are generally difficult to
determine~\cite{GourGuo2018,GuoGour2019}.

In continuous-variable systems, single-mode focal monogamy has been
established using Gaussian contangle for three-mode and fully symmetric
multimode Gaussian states~\cite{AdessoIlluminati2006}, and using Gaussian
tangle~\cite{HiroshimaAdessoIlluminati2007} or Gaussian R\'enyi-2
entanglement~\cite{AdessoGirolamiSerafini2012} for arbitrary multimode
Gaussian states with one mode per party.
Lami \textit{et al.}\ extended the Gaussian R\'enyi-2 monogamy relation
to arbitrary pure and mixed
Gaussian states, allowing every party, including the focal subsystem,
to contain an arbitrary number of modes~\cite{LamiHircheAdessoWinter2016}.
{These developments motivate the search for explicit, tight
bounds on cross-system pairwise entanglement for general multiqubit
pure states at fixed entanglement across the bipartition.}
}

{%
{In this Letter, we determine the optimal exponent $\alpha_{\mathrm W}$
for single-qubit EOF monogamy. \eofnew{For arbitrary four-qubit pure states
across a two-versus-two cut, we determine the sharp upper bound on the sum of
cross-pair EOF powers at fixed global EOF for every $\alpha\ge\alpha_{\mathrm W}$
and prove that this threshold is optimal.}}
\eofnew{We establish the same sharp boundary for arbitrary multiqubit pure
and mixed states across any bipartition whenever
$\alpha\ge\eofuniformexponent$. Cross-pair reductions give a sharp
lower bound on global EOF for arbitrary multiqubit mixed states and a
separate four-qubit lower bound at $\alpha_{\mathrm W}$ across a balanced
cut. Both bounds can thus be evaluated from local measurements without
full-state tomography.}
\eofnew{The same cross-pair reductions also bound entanglement cost
and can certify the dimension of entanglement across the cut.}
These results connect pairwise entanglement sharing with global
entanglement.}
\par
\endgroup

\readingcolor
\label{eof:setting}

\emph{Cross-system bounds for entanglement of formation}---We begin by recalling the basic definitions and notation used below.
{We write $\rho_{A\mid B}$ for a density operator on
$AB$ with the bipartition $A\mid B$ indicated. For a normalized
pure state $|\psi\rangle$, let $\rho_{A\mid B}=|\psi\rangle\langle\psi|$.
Its EOF is}~\cite{Bennett1996}
\begin{equation}
 {\Eform(\rho_{A\mid B})}=S(\rho_A),
 \label{eof:global-E}
\end{equation}
where $S(\rho)=-\operatorname{Tr}(\rho\log_2\rho)$ is the von Neumann
entropy and {$\rho_A=\operatorname{Tr}_B\rho_{A\mid B}$}.
For a mixed state {$\rho_{A\mid B}$}, EOF is defined by the convex-roof
construction, namely the minimum average pure-state EOF over all
pure-state decompositions of {$\rho_{A\mid B}$}.
{For a two-qubit reduction $\rho_{A_iB_j}$ of $\rho_{A\mid B}$}, Wootters'
formula~\cite{Wootters1998} gives
\begin{equation}
 {\Eform(\rho_{A_iB_j})}=
 h\!\left(\frac{1+\sqrt{1-\mathcal{C}_{A_iB_j}^{2}}}{2}\right),
 \label{eof:wootters}
\end{equation}
where $\mathcal{C}_{A_iB_j}$ is the concurrence of $\rho_{A_iB_j}$
and $h(p)=-p\log_2p-(1-p)\log_2(1-p)$ is the binary entropy,
with $0\log_2 0=0$.
The concurrence is evaluated as
\begin{equation}
 \mathcal{C}_{A_iB_j}=\max\{0,\ \lambda_1-\lambda_2-\lambda_3-\lambda_4\},
 \label{eof:concurrence}
\end{equation}
where $\lambda_1\ge\lambda_2\ge\lambda_3\ge\lambda_4\ge0$ are the
square roots of the eigenvalues of $\rho_{A_iB_j}\widetilde\rho_{A_iB_j}$.
The spin-flipped state is
\begin{equation}
 \widetilde\rho_{A_iB_j}
 =(\sigma_y\otimes\sigma_y)\rho_{A_iB_j}^{*}(\sigma_y\otimes\sigma_y),
 \label{eof:spin-flip}
\end{equation}
where $\sigma_y$ is the Pauli $y$ matrix and the asterisk denotes
complex conjugation in the computational basis.

For an arbitrary multiqubit state, the standard EOF monogamy
inequality is known to hold for powers $\alpha\ge\sqrt2$
~\cite{PhysRevA.90.024304}.
\begingroup
\readingcolor
{The following theorem determines the minimum exponent.}

\begin{theorem}
\label{eof:focal-theorem}
Let $\rho$ be any $n$-qubit state on $q_1,\ldots,q_n$, with $n\ge2$.
{Let $\alpha_{\mathrm W}=\ln 2/[-\ln h((2-\sqrt2)/4)]\simeq1.3608$.
For every $\alpha\ge \alpha_{\mathrm W}$,}
\begin{equation}
 \sum_{j=2}^{n}{\Eform(\rho_{q_1q_j})}^\alpha
 \le
 {\Eform(\rho_{q_1\mid q_2\cdots q_n})}^\alpha.
 \label{eof:single-qubit-monogamy}
\end{equation}
{For each $n\ge3$, $\alpha_{\mathrm W}$ is the smallest positive
exponent for which this inequality holds for every $n$-qubit state.}
\end{theorem}

\endgroup
The proof is given in {Sec.~\ref{app:focal-proof} of the Supplemental Material~\cite{EOFSupplementalMaterial}}.

\begingroup
\readingcolor
{The same exponent is optimal for bounding the sum
of cross-pair EOF powers at fixed global EOF across a two-versus-two cut.}

\begingroup
\begin{theorem}
\label{ext:theorem}
\label{eof:unrestricted-four-theorem}
Let $|\psi\rangle$ be any normalized four-qubit pure state across
\(A\mid B=A_1A_2\mid B_1B_2\) with global EOF
\eofnew{$\mathcal E=\Eform(\rho_{A\mid B})$}.
For every $\alpha\ge\alpha_{\mathrm W}$,
\begin{equation}
 \sum_{i,j=1}^{2}{\Eform(\rho_{A_iB_j})}^{\alpha}
 \le G^{(\alpha)}({\mathcal E}),
 \label{ext:eof}
\end{equation}
where the envelope is defined by
\begin{equation}
 G^{(\alpha)}(\mathcal E)=
 \lfloor\mathcal E\rfloor+
 \bigl(\mathcal E-\lfloor\mathcal E\rfloor\bigr)^\alpha.
 \label{eof:envelope}
\end{equation}
{The threshold $\alpha_{\mathrm W}$ is optimal, even when the
global EOF is restricted to $1<\mathcal E<2$.}
For every $\mathcal E=k+r\in[0,2]$, with $k=\lfloor\mathcal E\rfloor$,
equality is attained by $k$ cross-cut Bell pairs, one pure cross-cut
pair of EOF $r$ if $r>0$, and separable remaining pairs.
\eofrev{For $1<\mathcal E<2$ {and $\alpha\ge \alpha_{\mathrm W}$}, every
maximizer consists of one cross-cut Bell pair and one partially entangled pure cross-cut pair, up to relabeling
within each side and single-qubit unitaries.}
\end{theorem}
\endgroup

{\textit{Proof sketch.} Lemma~\ref{eof:concurrence-lemma} gives
\[
 Q:=\sum_{i,j=1}^{2}\mathcal C_{A_iB_j}^{2}
 \le 2\bigl(1-\operatorname{Tr}\rho_A^2\bigr)+8\sqrt{\det\rho_A}.
\]
For \(\mathcal E\le1\), the spectral entropy bound then gives
\(Q\le1\) and \(f(Q)\le\mathcal E\), with \(f\) as in
Eq.~\eqref{eof:wootters}. For \(x,y\ge0\) with \(x+y\le1\) and
\(\alpha\ge\alpha_{\mathrm W}\), Lemma~\ref{eof:optimal-scalar-lemma}
gives the first line. Wootters' formula and iteration give the second.
\[
 \begin{gathered}
 f(x)^\alpha+f(y)^\alpha\le f(x+y)^\alpha,\\
 \sum_{i,j=1}^{2} \Eform(\rho_{A_iB_j})^\alpha
 =\sum_{i,j=1}^{2} f\!\bigl(\mathcal C_{A_iB_j}^{2}\bigr)^\alpha
 \le f(Q)^\alpha\le\mathcal E^\alpha.
 \end{gathered}
\]
For \(1<\mathcal E<2\), focal monogamy applies if the entangled pairs
share a qubit.
For two disjoint pairs with EOFs \(e_1,e_2\in[0,1]\),
Ref.~\cite{DongStrongEOF} bounds their sum. For
\(\alpha\ge\alpha_{\mathrm W}\), convex allocation
(Lemma~\ref{eof:allocation}) puts the maximum at \(1\) and
\(\mathcal E-1\), giving
\[
 e_1+e_2\le\mathcal E
 \quad\Longrightarrow\quad
 e_1^\alpha+e_2^\alpha\le1+(\mathcal E-1)^\alpha.
\]
For three or four entangled pairs, we obtain the tighter bound
\[
 Q\le 2\bigl(1-\operatorname{Tr}\rho_A^2\bigr)
      +\tfrac{277}{50}\sqrt{\det\rho_A}.
\]
Together with certified scalar estimates, this gives strict inequality
in Eq.~\eqref{ext:eof} at \(\alpha_{\mathrm W}\). Lemma~\ref{eof:allocation}
preserves strictness at larger exponents.
At \(\mathcal E=2\), Theorem~\ref{eof:focal-theorem} bounds each focal sum
by \(1\), giving the required upper bound of \(2\).
See Supplemental Material, Sec.~\ref{app:extension}.\qed}

\endgroup

\begin{figure}[!htb]
 \centering
 \includegraphics[width=\columnwidth]{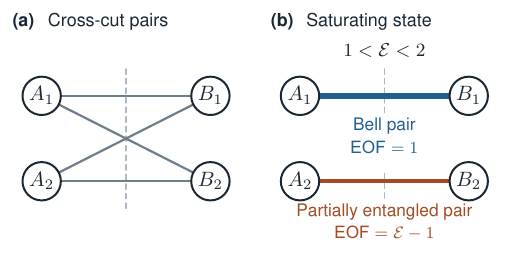}
 \caption{\eofnew{(a) The four gray links indicate the two-qubit reductions
 entering the sum in Eq.~\eqref{ext:eof}.
 (b) For \(1<\mathcal E<2\), a maximizing state is a product of a Bell pair
 and a partially entangled pure pair across the cut.}}
 \label{fig:four-qubit-concept}
\end{figure}

\eofnew{Figure~\ref{fig:four-qubit-concept} shows the cross-cut pairs and
the maximizing configuration. The sharp boundary is plotted in
Fig.~\ref{fig:four-qubit-sharp-bound} of the Supplemental Material.}

\eofnew{For four-qubit pure states with fixed global EOF
\(1<\mathcal E<2\) and fixed \(\alpha\ge\alpha_{\mathrm W}\), the
infidelity to the closest maximizing state is bounded by a constant
times the gap between the two sides of Eq.~\eqref{ext:eof}, provided
this gap is sufficiently small (Supplemental Material,
Sec.~\ref{app:four-stability}). For example, at \(\mathcal E=1.5\),
the sum of squared cross-pair EOFs has a maximum of \(1.25\).
A value of at least \(1.24\) guarantees a squared overlap greater
than \(0.9927\) with a product of a Bell pair and a pure pair of EOF
\(0.5\) across the cut.}

\eofnew{The following theorem gives a sufficient exponent independent
of the system size and the cut.}\par\nopagebreak[4]
\begingroup
\eofnewcolor
\begin{theorem}
\label{eof:uniform-theorem}
Let $\rho$ be any state of finitely many qubits across any bipartition
$A\mid B=A_1\cdots A_m\mid B_1\cdots B_{n_B}$ with global EOF $\mathcal E$.
\eofnew{For every $\alpha\ge\eofuniformexponent$,}
\begin{equation}
 \sum_{i=1}^{m}\sum_{j=1}^{n_B}{\Eform(\rho_{A_iB_j})}^\alpha
 \le G^{(\alpha)}(\mathcal E).
 \label{eof:uniform-bound}
\end{equation}
For each allowed value of $\mathcal E$, equality is attained by a
product of cross-cut Bell pairs, at most one partially entangled pure
cross-cut pair, and product spectators.
\end{theorem}
\endgroup

{\textit{Proof sketch.} At \(\alpha=2\), tracing out a qubit removes terms totaling
\(y\) from Eq.~\eqref{eof:uniform-bound} and leaves global EOF
\(\mathcal E'\). Induction bounds the remaining sum by
\(G^{(2)}(\mathcal E')\), so it suffices to find a qubit with
\[
 y\le G^{(2)}(\mathcal E)-G^{(2)}(\mathcal E').
\]
For \(\mathcal E\le1\), a bound on the sum of squared concurrences
over forests yields such a qubit. Above one ebit, every qubit in a
minimal counterexample would fail this test. EOF loss estimates,
the disjoint-pair bound~\cite{DongStrongEOF}, and rigorous interval
checks rule this out, with a separate argument for four-qubit mixed
states. Lemma~\ref{eof:allocation} extends the result to \(\alpha>2\).
See Supplemental Material, Sec.~\ref{app:uniform-eof}.\qed}

\begingroup
\eofnewcolor
We write $Y_\alpha(\rho)$ for the cross-pair sum on the left-hand side
of Eq.~\eqref{eof:uniform-bound}.
For $\alpha\ge\eofuniformexponent$, inverting the increasing envelope
on the right-hand side gives a sharp lower bound on the global EOF of
any multiqubit state, pure or mixed,
\begin{equation}
 \Eform(\rho_{A\mid B})\ge k+\bigl(Y_\alpha(\rho)-k\bigr)^{1/\alpha},
 \qquad k=\lfloor Y_\alpha(\rho)\rfloor.
 \label{eof:uniform-lower-bound}
\end{equation}
The states attaining Theorem~\ref{eof:uniform-theorem} also attain this
lower bound.
For $\beta>\alpha$, applying Lemma~\ref{eof:allocation} with
$\varphi(t)=t^{\beta/\alpha}$ to the summands of $Y_\alpha$ gives
$Y_\beta\le k+(Y_\alpha-k)^{\beta/\alpha}$. Inverting $G^{(\beta)}$
shows that the lower bound in Eq.~\eqref{eof:uniform-lower-bound} is
nonincreasing in the exponent, so $\alpha=\eofuniformexponent$ gives
\eofnew{the strongest estimate in this range.}
{ At this exponent the bound takes the form
\(\Eform(\rho_{A\mid B})\ge k+\sqrt{Y_2(\rho)-k}\), where \(k=\lfloor Y_2(\rho)\rfloor\).}
\endgroup

\begingroup
\eofnewcolor
For $\alpha\ge\alpha_{\mathrm W}$, the envelope satisfies
\begin{equation}
 G^{(\alpha)}(\mathcal E)
 \le\begin{cases}
 \mathcal E^\alpha,&0\le\mathcal E\le1,\\[3pt]
 \mathcal E,&1<\mathcal E.
 \end{cases}
 \label{eof:envelope-comparisons}
\end{equation}
Equality holds for $\mathcal E\le1$. For $\mathcal E=k+r>1$,
the inequality follows from $r^\alpha\le r$, with equality at integer
$\mathcal E$.
\endgroup

\begingroup
\readingcolor
{%
\eofnew{For every mixed state $\rho$ across the four-qubit cut
$A_1A_2\mid B_1B_2$ and every $\alpha\ge\alpha_{\mathrm W}$,
Theorem~\ref{ext:theorem} gives}
\begingroup
\eofnewcolor
\begin{equation}
 {\Eform(\rho_{A\mid B})}
 \ge\begin{cases}
 [Y_\alpha(\rho)]^{1/\alpha},&0\le Y_\alpha(\rho)\le1,\\[3pt]
 Y_\alpha(\rho),&1<Y_\alpha(\rho)\le2.
 \end{cases}
 \label{mix:four-unconditional}
\end{equation}
\endgroup
\eofnew{The minimum valid exponent is $\alpha_{\mathrm W}$, at which
the bound is strongest.}
\eofnew{To derive Eq.~\eqref{mix:four-unconditional}, combine
Eqs.~\eqref{ext:eof} and \eqref{eof:envelope-comparisons} to obtain
$Y_\alpha(\psi)\le\min\{S(\psi_A),S(\psi_A)^\alpha\}$
for every four-qubit pure state $\psi$. Since $\alpha>1$, convexity of
two-qubit EOF and of $x\mapsto x^\alpha$ makes
$Y_\alpha$ convex, while Minkowski's inequality makes
$Y_\alpha^{1/\alpha}$ convex as well.} Applying these inequalities
to any pure-state decomposition of $\rho$ and taking the infimum
of the average pure-state EOF proves Eq.~\eqref{mix:four-unconditional}.
\eofnew{The right-hand side, $\max\{Y_\alpha,Y_\alpha^{1/\alpha}\}$,
is nonincreasing in $\alpha$. For $0<\alpha<\alpha_{\mathrm W}$, the
$W$ state~\cite{deOliveira2014}
$|100\rangle/\sqrt{2}+(|010\rangle+|001\rangle)/2$, tensored with a
mixed qubit on the same side as its first qubit, has
$Y_\alpha>1=\mathcal E$.}
\eofnew{For $\mathcal E\le1$, Eq.~\eqref{mix:four-unconditional} gives
$Y_\alpha(\rho)\le\mathcal E^\alpha$, extending
Theorem~\ref{ext:theorem}'s bound to mixed states in this interval.}
{The pure paired states attaining Theorem~\ref{ext:theorem} also show
sharpness throughout this interval.}}

\eofnew{For a four-qubit state, which bound is tighter depends on the
state. Since both bounds use the same four two-qubit reductions, one
can take the larger of the estimates in
Eqs.~\eqref{eof:uniform-lower-bound} and \eqref{mix:four-unconditional}.}

\begingroup
\readingcolor
The entanglement cost \(E_C(\rho_{A\mid B})\) is the minimum asymptotic
number of Bell pairs consumed per copy to prepare \(\rho\) by local
operations and classical communication with vanishing error.
It equals the regularized EOF~\cite{HaydenHorodeckiTerhal2001},
\[
 E_C(\rho_{A\mid B})=
 \lim_{N\to\infty}\frac{\Eform(\rho_{A\mid B}^{\otimes N})}{N}.
\]
The same cross-cut reductions give a lower bound on this cost
for any multiqubit state and any bipartition,
\begin{equation}
 E_C(\rho_{A\mid B})\ge Y_2(\rho)
 =\sum_{i=1}^{m}\sum_{j=1}^{n_B}\Eform(\rho_{A_iB_j})^2 .
 \label{eof:cost-bound}
\end{equation}
Cross-copy marginals are product states, so
\(Y_2(\rho^{\otimes N})=N Y_2(\rho)\).
Theorem~\ref{eof:uniform-theorem} and \(G^{(2)}(x)\le x\) give
\(\Eform(\rho^{\otimes N})/N\ge Y_2(\rho)\).
Taking \(N\to\infty\) proves Eq.~\eqref{eof:cost-bound}.
Equations~\eqref{eof:uniform-lower-bound} and~\eqref{eof:cost-bound}
include pairs that share a qubit and complement the disjoint-pair
bound of Ref.~\cite{DongStrongEOF}. For the \(W\) state above,
the two pairs sharing the focal qubit each have EOF
\(e=h((2-\sqrt2)/4)>1/2\). Equation~\eqref{eof:cost-bound} thus
raises the cost estimate from \(e\) to \(2e^2\).
\par
\endgroup

\eofnew{For any multiqubit mixed state, the EOF and
entanglement-cost bounds above can be evaluated from the same
cross-cut two-qubit reductions. Their Pauli expectation values can
be obtained with local measurements, including randomized
measurements~\cite{HuangKuengPreskill2020}, without full-state tomography.
For comparison, the EOF bound of Chen \textit{et al.} uses information
about the global state, specifically its trace norms after partial
transposition and realignment~\cite{ChenAlbeverioFei2005EOF}.
Using only two-qubit reductions limits the detection range of
Eq.~\eqref{eof:uniform-lower-bound}.
A positive value in Eq.~\eqref{eof:uniform-lower-bound} implies that a
cross pair has a negative partial transpose~\cite{Horodecki1996Separability}.
Since partial trace preserves positivity, the global partial transpose
also has a negative eigenvalue, so their bound is positive as well.
The inclusion is strict. A partially dephased four-qubit GHZ state
retains a negative global partial transpose and has separable cross
pairs.}
\endgroup

\eofnew{Two-qubit data can also certify the entanglement dimension.
The Schmidt number \(r\) is the smallest integer such that \(\rho\)
is a mixture of pure states of Schmidt rank at most
\(r\)~\cite{TerhalHorodecki2000}. Each has entropy of entanglement
at most \(\log_2 r\), so \(\mathcal E\le\log_2 r\).
Equation~\eqref{eof:uniform-lower-bound} then gives
\begin{equation}
 r\ge\left\lceil 2^{k+\sqrt{Y_2-k}}\right\rceil,
 \qquad k=\lfloor Y_2\rfloor.
 \label{eof:schmidt-number-bound}
\end{equation}
For a two-versus-two cut, Eq.~\eqref{eof:schmidt-number-bound}
certifies \(r=4\) whenever \(Y_2\) exceeds
\(1+(\log_2 3-1)^2\simeq1.3422\).
Steinlechner \textit{et al.}~\cite{Steinlechner2017} used a Bell-state fidelity bound
to certify \(r=4\) for two photons, each encoding polarization and
energy--time qubits. Under their measurement assumptions, including
incoherent accidental coincidences in time bins separated by more
than the coherence time, their concurrence lower bounds (central
values \(0.978\) and \(0.912\)) give \(Y_2\gtrsim1.7033>1.3422\)
via Eq.~\eqref{eof:wootters}. These two pairs alone thus certify
\(r=4\) by Eq.~\eqref{eof:schmidt-number-bound} and give
\(\mathcal E\gtrsim1.8387\) ebits by Eq.~\eqref{eof:uniform-lower-bound}.}

\eofnew{Consider the product state
\[
 \sigma=\left(\bigotimes_{i=1}^{d}\sigma_{A_iB_i}\right)
 \otimes\sigma_{\mathrm{rest}},
 \qquad d=\min(m,n_B).
\]
Here each $\sigma_{A_iB_i}$ is an arbitrary two-qubit state and
$\sigma_{\mathrm{rest}}$ is an arbitrary state of the unpaired qubits,
if any. Equation~\eqref{eof:uniform-bound} holds at every
$\alpha\ge\alpha_{\mathrm W}$ for \mbox{$\rho=U\sigma U^\dagger$}, where
$U$ is a unitary on either entire subsystem (\mbox{$U=U_A\otimes I_B$}
or \mbox{$U=I_A\otimes U_B$}). The bound remains sharp at each global EOF, and
$\alpha_{\mathrm W}$ is optimal within this family for each cut with at
least three qubits. The same exponent range covers pure states of
Schmidt rank at most two across the cut, for which
$Y_\alpha\le\mathcal E^\alpha$ and $\mathcal E\le1$.
The Supplemental Material gives the proof for paired states in
Sec.~\ref{app:orbit-proof} and the proof and stability estimate for
Schmidt-rank-two pure states in Sec.~\ref{app:multiqubit-extensions}.}

\eofnew{The optimal four-qubit exponent and these multiqubit results
motivate the conjecture that Eq.~\eqref{eof:uniform-bound} holds at
$\alpha=\alpha_{\mathrm W}$ for every multiqubit pure state across any
bipartition. Convex allocation (Lemma~\ref{eof:allocation}) would then
give the bound for all $\alpha\ge\alpha_{\mathrm W}$. The optimality
in Theorem~\ref{ext:theorem} would make $\alpha_{\mathrm W}$ the
smallest exponent valid for all multiqubit pure states.}

\label{comparison:section}
{%
{\emph{Conclusions}---We determined the minimum exponent for single-qubit EOF monogamy.
For arbitrary four-qubit pure states across a balanced cut, we found
the sharp boundary on the sum of cross-pair EOF powers throughout the
full entanglement range and showed that the same exponent is optimal.}
\eofnew{For arbitrary multiqubit pure and mixed states across any bipartition,
we established the same sharp boundary for \eofnew{all
$\alpha\ge\eofuniformexponent$}. Products of cross-cut Bell pairs and at most one partially
entangled pure cross-cut pair attain the boundary at every allowed
global EOF, with any remaining qubits in product states.
Cross-pair reductions give a sharp lower bound on
global EOF for arbitrary multiqubit mixed states and a separate
four-qubit lower bound at $\alpha_{\mathrm W}$. Both bounds can be
evaluated from local measurements without full-state tomography.
\eofnew{A sufficiently high EOF lower bound certifies high-dimensional
entanglement across the cut. The sum of squared cross-pair EOFs also gives
a lower bound on the rate of Bell pairs needed to prepare the state.}
Whether the sharp boundary holds at $\alpha_{\mathrm W}$ for arbitrary
multiqubit pure states remains open.}}

\begin{acknowledgements}
\emph{Acknowledgments}---We set the research objectives and directed
the proof strategy. OpenAI Codex (Astra~6 and Astra~6.2) assisted with
\eofnew{parts of the mathematical derivations}. Codex also assisted with manuscript
preparation and figure formatting.
We checked the derivations and figures and take full responsibility for this work.

This work was supported by the National Natural Science
Foundation of China (Grants No. 12475009 and
No. 12075001), Anhui Provincial Key Research and
Development Plan (Grant No. 2022b13020004), Anhui
Province Science and Technology Innovation Project
(Grant No. 202423r06050004),  Anhui Provincial
University Scientific Research Major Project (Grant
No. 2024AH040008), and the Anhui Provincial Natural Science Foundation (Grant No.
2508085ZD001).
\end{acknowledgements}

\nocite{HornJohnson2013,Konrad2008}
\bibliography{references}

\onecolumngrid
\clearpage
\readingcolor
\fontsize{10.95}{13.2}\selectfont
\phantomsection
\pdfbookmark[0]{Supplemental Material}{supplemental-material}
\begin{center}
  \textbf{\large Supplemental Material for}\\[0.4em]
  \textbf{\large Revealing Entanglement Across Multiqubit Bipartitions with Two-Qubit Measurements}\\[0.6em]
  Dong-Dong Dong, Tariq Aziz, Xue-Ke Song, Liu Ye, and Dong Wang
\end{center}

\begingroup
\newcommand{\suppcontentsentry}[2]{%
  \noindent\hyperref[#1]{\ref*{#1}\quad #2}%
  \nobreak\dotfill\nobreak\pageref{#1}\par
}
\begin{center}
\begin{minipage}{0.86\linewidth}
{\centering\textbf{Contents}\par}
\smallskip
\suppcontentsentry{app:focal-proof}{Proof of Theorem~\ref*{eof:focal-theorem} (single-qubit monogamy)}
\suppcontentsentry{app:extension}{Proof of Theorem~\ref*{ext:theorem} (four-qubit pure states)}
\suppcontentsentry{app:uniform-eof}{Proof of Theorem~\ref*{eof:uniform-theorem} (arbitrary multiqubit states)}
\suppcontentsentry{app:orbit-proof}{Sharp bound for states prepared from independent pairs}
\suppcontentsentry{app:multiqubit-extensions}{Bounds and stability for Schmidt rank at most two}
\end{minipage}
\end{center}
\endgroup

\setcounter{secnumdepth}{3}
\setcounter{section}{0}
\setcounter{equation}{0}
\setcounter{figure}{0}
\renewcommand{\thesection}{S\arabic{section}}
\renewcommand{\thesubsection}{\thesection.\arabic{subsection}}
\renewcommand{\thesubsubsection}{\thesubsection.\arabic{subsubsection}}
\makeatletter
\renewcommand{\p@subsection}{}
\renewcommand{\p@subsubsection}{}
\makeatother
\renewcommand{\theequation}{S\arabic{equation}}
\renewcommand{\thefigure}{S\arabic{figure}}
\renewcommand{\theHsection}{supp.\arabic{section}}
\renewcommand{\theHsubsection}{\theHsection.\arabic{subsection}}
\renewcommand{\theHsubsubsection}{\theHsubsection.\arabic{subsubsection}}
\renewcommand{\theHequation}{supp.\arabic{equation}}
\renewcommand{\theHfigure}{supp.\arabic{figure}}

\begingroup
\readingcolor
\section{Proof of Theorem~\ref{eof:focal-theorem}}
\label{app:focal-proof}

\subsection[Scalar superadditivity at the optimal focal exponent]{{Scalar superadditivity at the optimal focal exponent}}
\label{app:focal-scalar}
Define
\[
 f(t)=h\!\left(\frac{1+\sqrt{1-t}}2\right),\qquad 0\le t\le1.
\]
Here $h(p)=-p\log_2p-(1-p)\log_2(1-p)$ is the binary entropy,
with $0\log_2 0=0$.
{Zhu and Fei~\cite{PhysRevA.90.024304} established
superadditivity of $f^\alpha$ for $\alpha\ge\sqrt2$.}
\begingroup
\begin{lemma}
\label{eof:optimal-scalar-lemma}
For $x,y\ge0$ with $x+y\le1$ and every $\alpha\ge \alpha_{\mathrm W}$,
\begin{equation}
 f(x)^\alpha+f(y)^\alpha\le f(x+y)^\alpha.
 \label{eof:optimal-scalar-superadditivity}
\end{equation}
\end{lemma}
\begin{proof}
First take $\alpha=\alpha_{\mathrm W}$. Write $s=x+y$ and suppose
$0<s<1$, with $t=x/s$.
With $H(s)=(\ln2)f(s)$, let $z=\sqrt{1-s}$ and $L=\operatorname{artanh}z$.
Since $H'(s)=L/(2z)$,
\[
 g(s)=-\frac{sH''(s)}{H'(s)}
 =\frac{z-(1-z^2)L}{2z^2L}
 =\frac{\displaystyle\sum_{j\ge0}\frac{z^{2j}}{(2j+1)(2j+3)}}
        {\displaystyle\sum_{j\ge0}\frac{z^{2j}}{2j+1}}.
\]
The last ratio is a weighted average of the decreasing sequence
$1/(2j+3)$. Increasing $z$ shifts weight toward larger $j$, so $g(s)$
increases with $s$. The quantity $\eta(s)=sH'(s)/H(s)$ is the average of
$1-g(v)$ over $0<v<s$ with weight $H'(v)$, since
$(vH'(v))'=(1-g(v))H'(v)$ and $vH'(v)\to0$ as $v\downarrow0$.
Hence $\eta$ decreases, and $g/\eta$ increases since both functions
are positive. For fixed $0<t<1$, the logarithmic derivative of
$f(st)/f(s)$ with respect to $s$ is $(\eta(st)-\eta(s))/s\ge0$.
By continuity we can bound this ratio by its value at $s=1$.
By symmetry under $t\mapsto1-t$, it suffices to prove
\begin{equation}
 f(t)^{\alpha_{\mathrm W}}+f(1-t)^{\alpha_{\mathrm W}}\le1
 \quad (0\le t\le1/2).
 \label{eof:optimal-symmetric-scalar}
\end{equation}

The definition gives $2 f(1/2)^{\alpha_{\mathrm W}}=1$.
The rational comparisons below establish $34/25<\alpha_{\mathrm W}<11/8$
and $g(3/8)/\eta(3/8)>3/8$. Thus $g(s)/\eta(s)>\alpha_{\mathrm W}-1$
on $[3/8,1]$, and $f^{\alpha_{\mathrm W}}$ is concave there by differentiation.
For $3/8\le t\le1/2$, concavity bounds the left-hand side of
Eq.~\eqref{eof:optimal-symmetric-scalar} by its value at $t=1/2$.

For $0<t\le2^{-24}$, put $u=(1-\sqrt{1-t})/2\le t/2$.
The entropy estimate $-u\ln u-(1-u)\ln(1-u)\le u(1-\ln u)$,
the increase of $u(1-\ln u)$, and $2\ln2>1$ give
$f(t)\le t(1+\ln(2/t))$. Since $\alpha_{\mathrm W}>4/3$ and $f(t)\le1$,
$f(t)^{\alpha_{\mathrm W}}\le t/2$ on this interval. Indeed,
$t^{1/3}(1+\ln(2/t))^{4/3}$ increases there and is less than $1/2$ at
$2^{-24}$, using $1+25\ln2<19$ and $19^4<128^3$.
Concavity of $f$ and $f'(1^-)=1/(2\ln2)$ give
$f(1-t)^{\alpha_{\mathrm W}}\le f(1-t)\le1-t/2$.

For the remaining interval $[2^{-24},3/8]$, bisect each interval $[a,b]$
until the upper enclosure of $f(b)^{34/25}+f(1-a)^{34/25}$ is at most
one. Monotonicity of $f$ and $34/25<\alpha_{\mathrm W}$ make this an upper
bound on the left-hand side of Eq.~\eqref{eof:optimal-symmetric-scalar}.
The certificate terminates with 199 intervals at maximum depth 19.
The arithmetic uses outward rounding on the grid $2^{-96}$, exact
integer root bounds, and the first 36 terms of the
$2\operatorname{artanh}((u-1)/(u+1))$ series for $\ln u$ after reducing
$u$ to $[1,2]$. The tail is bounded by $9/(4\cdot73\cdot3^{73})$.
The verification script is available in Ref.~\cite{EOFIntervalCertificates2026}.
The same arithmetic verifies the exponent bracket by comparing
$2f(1/2)^q$ to one at $q=34/25,11/8$, and verifies the curvature
comparison using $g(s)/\eta(s)=H(s)(z/s-L)/(zL^2)$.

The zero arguments follow by continuity. For $\alpha\ge \alpha_{\mathrm W}$,
apply $a^r+b^r\le(a+b)^r$ for $a,b\ge0$ and $r=\alpha/\alpha_{\mathrm W}\ge1$
to obtain Eq.~\eqref{eof:optimal-scalar-superadditivity}.
\end{proof}
\endgroup

\subsection{Focal monogamy for pure and mixed states}
\begin{proof}
For pure states, let $|\psi\rangle$ be an arbitrary $n$-qubit pure state.
{Write $\rho=|\psi\rangle\langle\psi|$, with
$\rho_{q_1\mid q_2\cdots q_n}$ denoting the full density operator
labeled by the focal cut.} With $q_1$ as the focal qubit, put
\[
 t_j=\mathcal C_{q_1q_j}^2,\qquad
 T=4\det\rho_{q_1}.
\]
The multiqubit CKW inequality gives
~\cite{CoffmanKunduWootters2000,OsborneVerstraete2006}
\begin{equation}
 \sum_{j=2}^{n}t_j\le T\le1.
 \label{eof:focal-ckw}
\end{equation}
For two-qubit reductions, Wootters' formula gives
${\Eform(\rho_{q_1q_j})}=f(t_j)$~\cite{Wootters1998}.
Across the pure-state cut $q_1\mid q_2\cdots q_n$,
${\Eform(\rho_{q_1\mid q_2\cdots q_n})}=S(\rho_{q_1})=f(T)$.
{For every $\alpha\ge \alpha_{\mathrm W}$, iterating
Eq.~\eqref{eof:optimal-scalar-superadditivity} and using the monotonicity
of $f$ gives}
\begin{equation}
\sum_{j=2}^{n}{\Eform(\rho_{q_1q_j})}^{\alpha}
 =\sum_{j=2}^{n}f(t_j)^\alpha
 \le f\!\left(\sum_{j=2}^{n}t_j\right)^\alpha
 \le f(T)^\alpha.
 \label{eof:focal-pure}
\end{equation}
This proves the pure-state assertion for arbitrary $n$.

For a mixed state, choose an optimal EOF decomposition
{$\rho=\sum_\ell w_\ell\rho^{(\ell)}$, where
$\rho^{(\ell)}=|\psi_\ell\rangle\langle\psi_\ell|$}. Then
\[
 {\Eform(\rho_{q_1\mid q_2\cdots q_n})
 =\sum_\ell w_\ell\Eform(\rho^{(\ell)}_{q_1\mid q_2\cdots q_n})}.
\]
Set $e_j={\Eform(\rho_{q_1q_j})}$ and
$e_j^\ell={\Eform(\rho^{(\ell)}_{q_1q_j})}$.
Linearity of partial trace and convexity of EOF give
$e_j\le\sum_\ell w_\ell e_j^\ell$.
Since {$\alpha\ge \alpha_{\mathrm W}>1$}, Minkowski's inequality yields
\begin{equation}
\begin{aligned}
 \left(\sum_{j=2}^{n}e_j^\alpha\right)^{1/\alpha}
 &\le\left[\sum_{j=2}^{n}\left(\sum_\ell w_\ell e_j^\ell\right)^\alpha\right]^{1/\alpha}\\
 &\le\sum_\ell w_\ell\left[\sum_{j=2}^{n}(e_j^\ell)^\alpha\right]^{1/\alpha}
 \le{\Eform(\rho_{q_1\mid q_2\cdots q_n})}.
 \end{aligned}
 \label{eof:focal-mixed}
\end{equation}
{The last inequality uses the pure-state result and the
optimality of the decomposition.} Raising both sides
to $\alpha$ proves Theorem~\ref{eof:focal-theorem}.
Ensembles approaching the convex-roof infimum give the same conclusion.
\end{proof}

\subsection{Attainability and bounds on the exponent}
To establish attainability, take
$\rho=\sigma_{q_1q_2}\otimes\tau_{q_3\cdots q_n}$.
Appending and discarding $\tau$ are local operations on the
nonfocal side. Thus ${\Eform(\rho_{q_1\mid q_2\cdots q_n})=\Eform(\sigma_{q_1q_2})}$, whereas
all other focal-pair EOF values vanish. This establishes
attainability at every allowed ${\Eform(\rho_{q_1\mid q_2\cdots q_n})}\in[0,1]$.

{To show that $\alpha_{\mathrm W}$ is optimal, consider}
the \(W\) state of de Oliveira \textit{et al.}~\cite{deOliveira2014}
\begin{equation}
 |\omega\rangle=
 \frac{|100\rangle}{\sqrt2}
 +\frac{|010\rangle+|001\rangle}{2}.
 \label{eof:focal-test-state}
\end{equation}
With the first qubit as focal, ${\Eform(\omega_{q_1\mid q_2q_3})}=1$
{for $\omega=|\omega\rangle\langle\omega|$}, and
$\mathcal C_{q_1q_2}^2=\mathcal C_{q_1q_3}^2=1/2$.
Any universal exponent must therefore satisfy
\begin{equation}
 \alpha\ge\frac{\ln2}{-\ln f(1/2)}
 \simeq1.3608.
 \label{eof:focal-necessary}
\end{equation}
Adding uncorrelated qubits preserves this constraint for every $n\ge3$.
{Together with sufficiency at $\alpha_{\mathrm W}$, this proves
optimality for each $n\ge3$.}

\subsection[Tripartite extension to \(2\times2\times d\)]{%
\texorpdfstring{{Tripartite extension to \(2\times2\times d\)}}{Tripartite extension to 2 x 2 x d}}
\label{app:focal-2x2d}
\begingroup
Let \(A\) and \(B\) be qubits and \(C\) a system of finite dimension
\(d\ge2\). For every pure or mixed state \(\rho\) on \(ABC\), with \(A\)
as the focal qubit and \(C\) treated as a single subsystem, one has
\begin{equation}
 \Eform(\rho_{A\mid B})^\alpha+\Eform(\rho_{A\mid C})^\alpha
 \le \Eform(\rho_{A\mid BC})^\alpha,
 \qquad \alpha\ge \alpha_{\mathrm W}.
 \label{eof:focal-2x2d}
\end{equation}
For every fixed \(d\ge2\), the exponent \(\alpha_{\mathrm W}\) is optimal.

\begin{proof}
For a cut \(A\mid X\) with \(A\) a qubit, let
\(\tau(\sigma_{A\mid X})\) be the tangle, the infimum of the average
\(4\det\sigma_A^{(\ell)}\) over pure-state decompositions
\(\sigma_{A\mid X}=\sum_\ell w_\ell\sigma_{A\mid X}^{(\ell)}\).
The EOF is at most the average of \(f(4\det\sigma_A^{(\ell)})\) over
each such decomposition. Concavity and continuity of \(f\), applied to
a sequence of decompositions approaching the tangle infimum, give
\(\Eform(\sigma_{A\mid X})\le f(\tau(\sigma_{A\mid X}))\).
Osborne and Verstraete's tripartite tangle inequality gives
\(\tau(\rho_{A\mid B})+\tau(\rho_{A\mid C})
\le\tau(\rho_{A\mid BC})\)~\cite[Eq.~(5)]{OsborneVerstraete2006}.
Their power-of-two dimension for \(C\) suffices by isometric embedding.
Both convex roofs are invariant under this embedding, since pure-state
decompositions stay in the embedded support and the focal reductions
are preserved.

For pure \(\rho\), write \(T=4\det\rho_A\). The tangle across
\(A\mid BC\) is \(T\) and the EOF is \(f(T)\). Applying
Eq.~\eqref{eof:optimal-scalar-superadditivity} to the two marginal
tangles, whose sum is at most \(T\le1\), then gives
Eq.~\eqref{eof:focal-2x2d}. For mixed \(\rho\), apply the
convexity and Minkowski argument in Eq.~\eqref{eof:focal-mixed} to
the two entries \(\Eform(\rho_{A\mid B})\) and \(\Eform(\rho_{A\mid C})\),
using a pure-state decomposition for the EOF across \(A\mid BC\).

For sharpness, embed the third qubit of
Eq.~\eqref{eof:focal-test-state} into \(C\). The two marginal EOFs
are both \(f(1/2)\) and the global EOF is one. Thus
\(2f(1/2)^\alpha\le1\) requires \(\alpha\ge \alpha_{\mathrm W}\).
\end{proof}
\endgroup
\endgroup


\begingroup
\readingcolor
\section[Proof of Theorem~\ref{ext:theorem}]{Proof of Theorem~\ref{ext:theorem}}
\label{app:extension}
\label{app:eof-unrestricted-four}

{We first bound the sum of squared cross-pair
concurrences, then combine this estimate with spectral and scalar
bounds to prove the four-qubit EOF boundary.}

\subsection[Concurrence bound]{Concurrence bound}
\label{app:concurrence-lemma}

\begingroup
\begin{lemma}
\label{eof:concurrence-lemma}
Let $|\psi\rangle$ be any normalized four-qubit pure state across
$A=A_1A_2$ and $B=B_1B_2$. Then
\begin{equation}
 \sum_{i,j=1}^{2}\mathcal C_{A_iB_j}^{2}
 \le 2\bigl(1-\operatorname{Tr}\rho_A^2\bigr)
       +8\sqrt{\det\rho_A}.
 \label{eof:global-budget-unrestricted}
\end{equation}
If $\det\rho_A>0$, equality holds if and only if the state
is a product of two entangled pure cross-system pairs, either
$|\phi\rangle_{A_1B_1}\otimes|\chi\rangle_{A_2B_2}$ or
$|\phi\rangle_{A_1B_2}\otimes|\chi\rangle_{A_2B_1}$.
\end{lemma}
\endgroup

\begin{proof}
Let $|\psi\rangle_{A_1A_2B_1B_2}$ be a normalized four-qubit pure state.
Throughout this proof, set $P=\operatorname{Tr}\rho_{A_1A_2}^2$,
$y=\sum_{i,j=1}^{2}\mathcal C_{A_iB_j}^2$, and
$\ell=\sqrt{\det\rho_{A_1A_2}}$. We first establish the inequality
by bounding the total pairwise deficit, and then determine
the equality cases when $\ell>0$.

\subsubsection{Reducing the bound to a total deficit estimate}

\begingroup
The first task is to prove the spectral inequality in
Lemma~\ref{eof:concurrence-lemma}. For a two-qubit
marginal $\rho$, its spin-flipped matrix is
$\widetilde\rho=(\sigma_y\otimes\sigma_y)\rho^*
(\sigma_y\otimes\sigma_y)$.
Let $s_1\ge s_2\ge s_3\ge s_4\ge0$ be the nonnegative square
roots of the eigenvalues of $\rho\widetilde\rho$.
Suppressing the pair label and writing $[x]_+=\max\{x,0\}$, set
\begin{equation}
\begin{gathered}
 {\mathcal{C}}=[s_1-s_2-s_3-s_4]_+,\qquad
 \operatorname{Tr}(\rho\widetilde\rho)=\sum_j s_j^2,\\
 d=\operatorname{Tr}(\rho\widetilde\rho)-{\mathcal{C}}^2\ge0.
 \end{gathered}
 \label{eof:conc-edge-deficit}
\end{equation}
Thus $d$ is the difference between the spin-flip overlap
$\operatorname{Tr}(\rho\widetilde\rho)$ and the squared concurrence.
Let $\mathcal K=\{A_1B_1,A_1B_2,A_2B_1,A_2B_2\}$ be the set of
cross-system pairs and $\mathcal D=\sum_{I\in\mathcal K}d_I$ the total
deficit. Then $y=\sum_{I\in\mathcal K}
\operatorname{Tr}(\rho_I\widetilde\rho_I)-\mathcal D$.
\par\endgroup

\begingroup
To evaluate the sum of overlaps, define the spin-flipped
four-qubit state
$|\widetilde\psi\rangle=\sigma_y^{\otimes4}|\psi^*\rangle$
and its overlap with the original state,
\begin{equation}
h=\langle\widetilde\psi|\psi\rangle.
\label{eof:conc-global-overlap}
\end{equation}
Here complex conjugation is taken in the computational basis.
For $\mathcal{P}_I=\operatorname{Tr}\rho_I^2$, spin-flip expansion gives
$\operatorname{Tr}(\rho_{ij}\widetilde\rho_{ij})
=1-\mathcal{P}_i-\mathcal{P}_j+\mathcal{P}_{ij}$ and
$|h|^2=2-2\sum_i\mathcal{P}_i
+2(\mathcal{P}_{A_1A_2}+\mathcal{P}_{A_1B_1}+\mathcal{P}_{A_1B_2})$,
where the sum runs over $i=A_1,A_2,B_1,B_2$.
The complementary marginals of a pure state have equal
purities. {Summing the four cross-system overlaps therefore gives}
\begin{equation}
y=2(1-P)+|h|^2-{\mathcal{D}}.
\label{eof:conc-budget}
\end{equation}
Consequently, the desired upper bound on $y$ is equivalent to
\begin{equation}
{\mathcal{D}}\ge |h|^2-8\ell.
\label{eof:conc-deficit-target}
\end{equation}
We will establish this estimate by first bounding each pair
deficit and then relating the data of the different pairs.
The proof separates states with a zero cross-system
concurrence from states with four positive concurrences.
\par\endgroup

\subsubsection{Lower bounds for a single pair deficit}

To bound $d$ in Eq.~\eqref{eof:conc-edge-deficit}, we need
matrix expressions for the spin-flip roots of a two-qubit
marginal. For a pair $I$, reshape the state amplitudes into
a coefficient matrix $M_I$, with $I$ as the row index and
its complement as the column index. Both indices are ordered
as $00,01,10,11$; for example,
$(M_{A_1A_2})_{a_1a_2,b_1b_2}=\psi_{a_1a_2b_1b_2}$ and
$\rho_{A_1A_2}=M_{A_1A_2}M_{A_1A_2}^{\dagger}$.
Set
\begin{equation}
J=\sigma_y\otimes\sigma_y,\qquad
 T_I=M_I^{\mathsf T}JM_I,\qquad Q_I=T_IJ.
 \label{eof:conc-spin-matrices}
\end{equation}
The singular values of $T_I$ are precisely the spin-flip
roots $s_j$ of $\rho_I$. Multiplication by the unitary $J$
preserves these singular values. Contracting the state
coefficients also gives $\operatorname{Tr}Q_I=h$.

We now extract a quantity that can be bounded by the
pairwise products $s_js_k$: the second elementary symmetric
function of the eigenvalues of $Q_I$,
\begin{equation}
e_I=\frac{(\operatorname{Tr}Q_I)^2-\operatorname{Tr}(Q_I^2)}2.
\label{eof:conc-second-coefficient}
\end{equation}
Since $e_I=\operatorname{Tr}(\wedge^2 Q_I)$ and the singular
values of $\wedge^2 Q_I$ are $s_j s_k$ for $j<k$
~\cite{HornJohnson2013},
\begingroup
\begin{equation}
\begin{aligned}
|e_I|
&\le \sum_{j<k}s_j s_k
\le \frac{3}{2}\operatorname{Tr}(\rho\widetilde{\rho}),\\
|h^2-2e_I|
&=|\operatorname{Tr}Q_I^2|
\le \operatorname{Tr}(\rho\widetilde{\rho}).
\end{aligned}
\label{eof:conc-basic-edge-estimates}
\end{equation}
\endgroup
The last inequality follows from
$|\operatorname{Tr}(Q_I^2)|\le\sum_{jk}|(Q_I)_{jk}||(Q_I)_{kj}|
\le\|Q_I\|_{\mathrm F}^2=\operatorname{Tr}(\rho_I\widetilde\rho_I)$.
The determinant is related to the same roots by
$\det\rho=s_1s_2s_3s_4$.
For a zero-concurrence pair the preceding estimates give
\begin{equation}
{\mathcal{C}}=0\quad\Longrightarrow\quad
 d\ge\max\{|h^2-2e_I|,\,2|e_I|/3\},\qquad d\ge4\sqrt{\det\rho}.
 \label{eof:conc-zero-edge}
\end{equation}
where the second inequality is the arithmetic--geometric mean
inequality applied to $s_j^2$.
\par

\begingroup
For ${\mathcal{C}}>0$, set $t=s_2+s_3+s_4$ and
$v=s_2s_3+s_2s_4+s_3s_4$, so that $s_1={\mathcal{C}}+t$ and $v\le t^2/3$.
Then
\begin{equation}
d=2{\mathcal{C}}t+2t^2-2v\ge |e_I|+{\mathcal{C}}t,\qquad
 |e_I|\le {\mathcal{C}}t+\frac43t^2.
 \label{eof:conc-positive-edge-intermediate}
\end{equation}
Indeed, $|e_I|\le s_1t+v$ and
$d-(s_1t+v)={\mathcal{C}}t+t^2-3v\ge {\mathcal{C}}t$.
Solving the second inequality for $t$ proves
\begin{equation}
d\ge G_{\mathcal{C}}(|e_I|):=
|e_I|+\frac38\left(\sqrt{{\mathcal{C}}^4+\frac{16}{3}|e_I|{\mathcal{C}}^2}-{\mathcal{C}}^2\right)
\ge |e_I|.
\label{eof:conc-G-bound}
\end{equation}
\par\endgroup

\begingroup
A second estimate, retaining the determinant, is
\begin{equation}
d\ge F_{\mathcal{C}}(\sqrt{\det\rho}):=\sqrt{48\det\rho+36{\mathcal{C}}^{4/3}(\det\rho)^{2/3}}.
\label{eof:conc-F-bound}
\end{equation}
To prove it, choose $t_*\ge t$ from $d=2{\mathcal{C}}t_*+4t_*^2/3$,
and put $r=t_*/3$ and $m_*^2=({\mathcal{C}}+3r)r^3$.
The arithmetic--geometric mean inequality implies
$\det\rho\le({\mathcal{C}}+t)(t/3)^3\le m_*^2$, while
\begin{equation}
\begin{gathered}
 d^2-48m_*^2=12{\mathcal{C}}r^2(3{\mathcal{C}}+8r),\\
 (3{\mathcal{C}}+8r)^3-27{\mathcal{C}}({\mathcal{C}}+3r)^2
 =54{\mathcal{C}}^2r+333{\mathcal{C}}r^2+512r^3\ge0.
 \end{gathered}
 \label{eof:conc-F-certificate}
\end{equation}
It follows that
$d^2\ge48m_*^2+36{\mathcal{C}}^{4/3}m_*^{4/3}$, which proves
Eq.~\eqref{eof:conc-F-bound}. In particular, every pair with positive concurrence
obeys $d\ge4\sqrt3\,\sqrt{\det\rho}$, strictly if $\det\rho>0$.
Together with Eq.~\eqref{eof:conc-zero-edge}, this proves the
unconditional estimate $d\ge4\sqrt{\det\rho}$.
\par\endgroup

\subsubsection{Relating the estimates for different pairs}

The preceding bounds apply to each pair separately. To
control their sum using $\ell=\sqrt{\det\rho_{A_1A_2}}$
for the target bipartition, we must use the fact that all marginals come from the
same pure state. Denote the determinants of the three
balanced-cut coefficient matrices by
\begin{equation}
L=\det M_{A_1A_2},\qquad M=\det M_{A_1B_1},\qquad N=\det M_{A_1B_2}.
 \label{eof:conc-invariants}
\end{equation}
Since $\rho_{A_1A_2}=M_{A_1A_2}M_{A_1A_2}^{\dagger}$, we have $|L|=\ell$.
Expanding these determinants and the expressions for $e_I$
gives the polynomial identities
\begin{equation}
\begin{gathered}
 L-M+N=0,\qquad e_{A_1A_2}=h^2/4+2L-4M,\\
 e_{A_1B_1}=h^2/4-4L+2M,\qquad e_{A_1B_2}=h^2/4+2L+2M.
 \end{gathered}
 \label{eof:conc-quartic-identities}
\end{equation}
They hold for arbitrary complex amplitudes.

Exchanging the two sides of a balanced bipartition leaves
the characteristic polynomial of $Q_I$ unchanged. Thus the
pairing $X=(A_1B_1,A_2B_2)$ has a common value
$e_X:=e_{A_1B_1}=e_{A_2B_2}$, while $Z=(A_1B_2,A_2B_1)$ has
$e_Z:=e_{A_1B_2}=e_{A_2B_1}$. Equation~\eqref{eof:conc-quartic-identities}
therefore links the two pairings through
\begin{equation}
\begin{gathered}
 e_Z-e_X=6L,\qquad e_{A_1A_2}+e_X+e_Z=3h^2/4,\\
 h^2=2e_X+2e_Z-4(M+N)=4e_X-8N+8L=4e_Z-8M-8L.
 \end{gathered}
 \label{eof:conc-matching-identities}
\end{equation}

\begingroup
The determinant terms also agree within each pairing.
Since $|M|=\sqrt{\det\rho_{A_1B_1}}=\sqrt{\det\rho_{A_2B_2}}$ and
$|N|=\sqrt{\det\rho_{A_1B_2}}=\sqrt{\det\rho_{A_2B_1}}$, the four
individual bounds $d\ge4\sqrt{\det\rho}$ can be summed.
Then $L=M-N$ gives
\begin{equation}
{\mathcal{D}}\ge8(|M|+|N|)\ge8\ell.
\label{eof:conc-total-determinant}
\end{equation}
We now combine these relations with the single-pair bounds
to prove Eq.~\eqref{eof:conc-deficit-target} in each case.
\par\endgroup

\subsubsection{States with at least one zero concurrence}

We first prove Eq.~\eqref{eof:conc-deficit-target} when at
least one cross-system concurrence vanishes.

\begingroup
If all positive cross-system concurrences share one qubit,
their squared sum is at most $2(1-P)$.
For example, measure $A_2$ in any orthonormal basis to obtain
pure conditional states $|\psi_k\rangle_{A_1B_1B_2}$ with
probabilities $p_k$. Convexity of squared two-qubit concurrence,
the three-qubit CKW inequality~\cite{CoffmanKunduWootters2000}, and concavity
of linear entropy give
\begin{equation}
\begin{aligned}
 \mathcal C_{A_1B_1}^2+\mathcal C_{A_1B_2}^2
 &\le\sum_k p_k\bigl(\mathcal C_{A_1B_1,k}^2+\mathcal C_{A_1B_2,k}^2\bigr)\\
 &\le\sum_k2p_k(1-\operatorname{Tr}\rho_{B_1B_2,k}^2)
 \le2(1-\operatorname{Tr}\rho_{B_1B_2}^2)=2(1-P).
 \end{aligned}
 \label{eof:conc-star-bound}
\end{equation}
Relabeling proves the other cases. It remains to treat a
complete positive matching, which may be taken as $A_1B_1,A_2B_2$.
\par\endgroup

\begingroup
If exactly one of the pairs $A_1B_2$ and $A_2B_1$ has positive concurrence,
Eqs.~\eqref{eof:conc-zero-edge} and \eqref{eof:conc-G-bound}
give ${\mathcal{D}}\ge2|e_X|+|e_Z|+|h^2-2e_Z|$.
Since $|h|^2\le2|e_Z|+|h^2-2e_Z|$ and $|e_Z|\le |e_X|+6\ell$,
\begin{equation}
\begin{gathered}
{\mathcal{D}}\ge |h|^2+|e_X|-6\ell,\\
y\le2(1-P)+6\ell-|e_X|\le2(1-P)+8\ell.
\end{gathered}
\label{eof:conc-three-positive}
\end{equation}
\par\endgroup

\begingroup
If both $A_1B_2,A_2B_1$ have zero concurrence, put
$v_0=\max\{|h^2-2e_Z|,2|e_Z|/3\}$. Then
\begin{equation}
\begin{aligned}
{\mathcal{D}}&\ge2|e_X|+2v_0\ge2|e_Z|-12\ell+2v_0\\
 &\ge\frac52|e_Z|+\frac54|h^2-2e_Z|-12\ell
 \ge\frac54|h|^2-12\ell.
\end{aligned}
\label{eof:conc-one-matching}
\end{equation}
The middle step follows from
$2v_0\ge|e_Z|/2+5|h^2-2e_Z|/4$.
Combining Eqs.~\eqref{eof:conc-one-matching} and
\eqref{eof:conc-total-determinant}
using weights $4/5$ and $1/5$ gives
${\mathcal{D}}\ge |h|^2-8\ell$. Equation~\eqref{eof:conc-budget} therefore
proves Lemma~\ref{eof:concurrence-lemma} for every state with a zero cross-system
concurrence.
\par\endgroup

\subsubsection{States with four positive concurrences}

\begingroup
We can assume $y>2(1-P)$, since otherwise the desired
bound is immediate. First, exterior-square Cauchy--Schwarz gives
\begin{equation}
|e_{A_1A_2}|\le\|\wedge^2Q_{A_1A_2}\|_*
 \le\|\wedge^2M_{A_1A_2}\|_F^2
 =\sum_{j<k}\lambda_j\lambda_k=\frac{1-P}{2}.
 \label{eof:conc-exterior-purity}
\end{equation}
where $\lambda_j$ are the eigenvalues of $\rho_{A_1A_2}$ and
$\|\cdot\|_*$ is the trace norm. The matrix $\wedge^2J$
is unitary. Since all four concurrences are positive,
${\mathcal{D}}\ge2(|e_X|+|e_Z|)\ge3|h|^2/2-(1-P)$ by
Eq.~\eqref{eof:conc-matching-identities}. Together with the
budget identity, this yields
\begin{equation}
\begin{gathered}
y\le3(1-P)-\frac12|h|^2,\\
0<{\mathcal{D}}\le8(1-P)-3y<2(1-P)<y.
\end{gathered}
\label{eof:conc-small-deficit}
\end{equation}
The case ${\mathcal{D}}=0$ is impossible here: the edge estimates would
give $e_X=e_Z=M=N=0$, and hence $h=0$ and $y=2(1-P)$.
\par\endgroup

\paragraph{Combining the four deficit bounds}

The condition $0<{\mathcal{D}}<y$ now allows us to combine the two
single-pair estimates into a bound on their sum. We prove
the following scalar implication for arbitrary nonnegative
deficits, so that it can also be applied after subtracting
a known excess from some of them.

\noindent\textbf{Claim (scalar deficit estimate).}
Let ${\mathcal{C}}_i>0$ for $i=1,\ldots,4$, and let $E,m,d_i^*\ge0$ satisfy
\begin{equation}
\begin{gathered}
 d_i^*\ge G_{{\mathcal{C}}_i}(E),\qquad d_i^*\ge F_{{\mathcal{C}}_i}(m),\\
 y=\sum_i {\mathcal{C}}_i^2>{\mathcal{D}}_*:=\sum_i d_i^*>0.
 \end{gathered}
 \label{eof:conc-scalar-assumptions}
\end{equation}
Then
\begin{equation}
4E+8m<{\mathcal{D}}_*.
\label{eof:conc-scalar-conclusion}
\end{equation}

\noindent\textit{Proof of the claim.} Both
$\varphi_E(z)=\frac38(\sqrt{z^2+16Ez/3}-z)$ and
$f_m(z)=\sqrt{48m^2+36m^{4/3}z^{2/3}}$ are nondecreasing and
concave on $z\ge0$. Applying concavity to $\varphi_E$, and
to $f_m-f_m(0)$, respectively, gives
\begin{align}
{\mathcal{D}}_*&\ge4E+\frac38\left(\sqrt{y^2+16Ey/3}-y\right),\nonumber\\
{\mathcal{D}}_*&\ge12\sqrt3\,m+\sqrt{48m^2+36y^{2/3}m^{4/3}}.
\label{eof:conc-scalar-sums}
\end{align}
For example, a concave function $f$ with $f(0)=0$ satisfies
$\sum_i f(z_i)\ge f(\sum_i z_i)$, by applying concavity to
each $z_i/(\sum_jz_j)$.
Put $\eta=y/{\mathcal{D}}_*>1$, $e=E/{\mathcal{D}}_*$, and $\mu=m/{\mathcal{D}}_*$.
The two inequalities in Eq.~\eqref{eof:conc-scalar-sums} imply
\begin{equation}
e<\frac5{24},\qquad \mu<\frac3{128}.
 \label{eof:conc-scalar-upper}
\end{equation}
For the first inequality, the normalized right-hand side at
$\eta=1,e=5/24$ is $(11+3\sqrt{19})/24>1$.
For the second, at $\eta=1,\mu=3/128$ it is strictly greater than
\begin{equation}
\frac{171}{352}+\sqrt{\frac{1917}{7168}}>1,\qquad
 \frac{1917}{7168}-\left(\frac{181}{352}\right)^2=\frac{1315}{433664}>0.
 \label{eof:conc-scalar-rational-check}
\end{equation}
Here we used $\sqrt3>19/11$ and $(3/128)^{1/3}>2/7$.
Monotonicity gives Eq.~\eqref{eof:conc-scalar-upper}.

Suppose, contrary to Eq.~\eqref{eof:conc-scalar-conclusion},
that $4e+8\mu\ge1$. Equation~\eqref{eof:conc-scalar-upper}
then gives $e>13/64$ and $\mu>1/48$.
Set $z_i={\mathcal{C}}_i^2/y$, with $\sum_i z_i=1$.
The two individual lower bounds imply
\begin{equation}
\begin{gathered}
\frac{d_i^*}{{\mathcal{D}}_*}>
\frac{13}{64}+\frac38
\left(\sqrt{z_i^2+\frac{13}{12}z_i}-z_i\right),
\\
\frac{d_i^*}{{\mathcal{D}}_*}>6(1/48)^{2/3}z_i^{1/3}.
\end{gathered}
\label{eof:conc-scalar-individual}
\end{equation}
If $z_i\le13/15$, the first expression exceeds
$13/64+3z_i/16$, because
$\sqrt{z_i^2+13z_i/12}\ge3z_i/2$.
If $z_i\ge13/15$, the cube of the second expression is at
least $13/160>(25/64)^3$, while
$13/64+3z_i/16\le25/64$.
Thus $d_i^*/{\mathcal{D}}_*>13/64+3z_i/16$ in either case.
Summing gives $1>4(13/64)+3/16=1$, a contradiction.
This proves the claim. \hfill$\square$

For later use, if ${\mathcal{D}}_*=0$, the individual
nonnegative bounds force $E=m=0$, so that
$4E+8m\le {\mathcal{D}}_*$ still holds.

\paragraph{Applying the scalar implication to the two pairings}

\begingroup
Let $E=\min\{|e_X|,|e_Z|\}$ and $m=\min\{|M|,|N|\}$.
\par\endgroup

\begingroup
\noindent\textit{Minima in different pairings.}
If the two minima occur in different pairings, for example
$E=|e_X|$ and $m=|N|$, then
$|h|^2\le4E+8m+8\ell$ by
Eq.~\eqref{eof:conc-matching-identities}.
All four true deficits satisfy the common lower bounds
$G_{{\mathcal{C}}_i}(E)$ and $F_{{\mathcal{C}}_i}(m)$.
The scalar implication and Eq.~\eqref{eof:conc-small-deficit} give
$4E+8m<{\mathcal{D}}$, and therefore $y<2(1-P)+8\ell$.
The reverse ordering is identical. Ties can also be included
in this case.
\par\endgroup

\begingroup
\noindent\textit{Minima in the same pairing.}
Here the larger parameters force an extra deficit that
must be retained. Suppose that both minima occur in $X$:
$E=|e_X|<|e_Z|$ and $m=|M|<|N|$.
Set $\Delta E=|e_Z|-|e_X|$, $\Delta m=|N|-|M|$, and
$\delta=\min\{\Delta E,4\sqrt3\,\Delta m\}$.
The functions in the pairwise bounds satisfy
\begin{equation}
\partial_EG_{\mathcal{C}}(E)\ge1,\qquad
 \partial_mF_{\mathcal{C}}(m)\ge4\sqrt3\quad(m>0).
 \label{eof:conc-slope-bounds}
\end{equation}
For the second assertion, write $z={\mathcal{C}}^{4/3}m^{1/3}$.
The derivative is $(48m+24z)/F_{\mathcal{C}}(m)$, and
\begin{equation}
(48m+24z)^2-48F_{\mathcal{C}}(m)^2=576z(m+z)\ge0.
\label{eof:conc-slope-certificate}
\end{equation}
Integrating the derivative bounds, including $m=0$ by
continuity, shows that subtracting $\delta$ from each of
$d_{A_1B_2},d_{A_2B_1}$ leaves four nonnegative numbers $d_i^*$
which still obey both common bounds $G_{{\mathcal{C}}_i}(E)$ and
$F_{{\mathcal{C}}_i}(m)$. Their sum is ${\mathcal{D}}_*={\mathcal{D}}-2\delta<y$.
The scalar implication, including its zero endpoint, gives
\begin{equation}
4E+8m\le {\mathcal{D}}-2\delta.
\label{eof:conc-adjusted-deficit}
\end{equation}
If $\Delta E\le4\sqrt3\,\Delta m$, the symmetric expression
for $h^2$ in Eq.~\eqref{eof:conc-matching-identities} implies
\begin{equation}
\begin{gathered}
|h|^2\le4E+8m+2\Delta E+4\Delta m\le {\mathcal{D}}+4\Delta m,
\\
 y\le2(1-P)+4\Delta m\le2(1-P)+4\ell.
\end{gathered}
\label{eof:conc-same-minimum-first}
\end{equation}
Here $\Delta m=||N|-|M||\le|N-M|=\ell$.
If $\Delta E\ge4\sqrt3\,\Delta m$, use instead
$h^2=4e_X-8N+8L$ to obtain
\begin{equation}
\begin{gathered}
|h|^2\le4E+8m+8\Delta m+8\ell
\le {\mathcal{D}}+8\ell-8(\sqrt3-1)\Delta m,
\\
 y<2(1-P)+8\ell.
\end{gathered}
\label{eof:conc-same-minimum-second}
\end{equation}
Interchanging $X$ and $Z$ proves the case where both minima
occur in $Z$. This exhausts all orderings and completes the
universal inequality. In particular, when $\ell>0$, a state
with four positive cross-system concurrences cannot saturate it.
\par\endgroup

\subsubsection{Equality for positive determinant}

\begingroup
Assume $\ell>0$ and $y=2(1-P)+8\ell$.
The preceding cases exclude a star, three positive edges,
and four positive edges. Thus, after relabeling, only $A_1B_1$
and $A_2B_2$ have positive concurrence.
Equality in the positive weighted combination following
Eq.~\eqref{eof:conc-one-matching} forces
\begin{equation}
|h|^2=16\ell,\qquad {\mathcal{D}}=8\ell.
 \label{eof:conc-equality-budget}
\end{equation}
All inequalities in ${\mathcal{D}}\ge8(|M|+|N|)\ge8\ell$ must therefore
be equalities. Since the positive edges satisfy
$d\ge4\sqrt3\,|M|$, whereas every edge satisfies
$d\ge4\sqrt{\det\rho}$,
one obtains
\begin{equation}
\begin{gathered}
|M|=0,\quad |N|=\ell,\\
d_{A_1B_1}=d_{A_2B_2}=0,\quad
d_{A_1B_2}=d_{A_2B_1}=4\ell.
\end{gathered}
\label{eof:conc-equality-marginals}
\end{equation}
For $A_1B_2$ and $A_2B_1$, equality in the arithmetic--geometric
mean inequality makes all four spin-flip roots equal to
$\sqrt\ell$. These marginals are positive definite.
\par\endgroup

For a positive definite two-qubit state $\rho$, equal
spin-flip roots $s>0$ imply
$\rho^{1/2}\widetilde\rho\rho^{1/2}=s^2I$, so that
$\widetilde\rho=s^2\rho^{-1}$.
Writing $K=\log\rho$ gives $K+\widetilde K=(\log s^2)I$.
Spin flip changes the sign of one-qubit Pauli terms and
preserves two-qubit Pauli terms. Hence the Hermitian Pauli
expansion of $K$ has no two-qubit terms:
$K=k_0I+K_1\otimes I+I\otimes K_2$.
Exponentiating proves that $\rho$ is a product state.
Therefore
\begin{equation}
\rho_{A_1B_2}=\rho_{A_1}\otimes\rho_{B_2},\qquad
 \rho_{A_2B_1}=\rho_{A_2}\otimes\rho_{B_1}.
 \label{eof:conc-equality-products}
\end{equation}

For each active pair, ${\mathcal{C}}>0$ and $d=0$ force
$s_2=s_3=s_4=0$, by Eq.~\eqref{eof:conc-positive-edge-intermediate}.
Thus
\[
 \operatorname{rank}(M_{A_1B_1}^{\mathsf T}JM_{A_1B_1})=1.
\]
If $r=\operatorname{rank}M_{A_1B_1}$, Sylvester's inequality
gives $1\ge2r-4$, and consequently $r\le2$.
If $r=1$, the desired factorization across $A_1B_1\mid A_2B_2$ follows.
Suppose instead that $r=2$.
The bilinear form $v^{\mathsf T}Jw$ restricted to
$V=\operatorname{ran}\rho_{A_1B_1}$ then has rank one. Let $w\ne0$
span its one-dimensional radical. Since $w^{\mathsf T}Jw=0$,
the vector $w$ is a product vector. A local unitary on each physical qubit
can map this vector to $|00\rangle$; orthogonality with
respect to the bilinear form excludes a $|11\rangle$
component throughout $V$. Hence
\begin{equation}
V=\operatorname{span}\{|00\rangle,\alpha|01\rangle+\beta|10\rangle\},\qquad
 |\alpha|^2+|\beta|^2=1,\quad\alpha\beta\ne0.
 \label{eof:conc-tangent-support}
\end{equation}
The complementary support in $A_2B_2$ has the same form,
with coefficients $\gamma,\delta\ne0$.

Let $E$ and $F$ be the corresponding isometries, each mapping one
logical qubit into $A_1B_1$ and $A_2B_2$, respectively.
The pure state is $(E\otimes F)|\omega\rangle$.
Tracing out $B_1$ after $E$ induces the map
\begin{equation}
\Lambda_{A_1}\begin{pmatrix}x&z\\w&y\end{pmatrix}
=\begin{pmatrix}x+|\alpha|^2y&\beta^*z\\
\beta w&|\beta|^2y\end{pmatrix}.
\label{eof:conc-invertible-map}
\end{equation}
It is an invertible linear map on $2\times2$ matrices,
because $\beta\ne0$. The analogous map $\Lambda_{B_2}$ is
invertible because $\gamma\ne0$.
Let $\omega_1$ and $\omega_2$ denote the two reduced states
of $|\omega\rangle$. Equation~\eqref{eof:conc-equality-products}
then implies
\begin{equation}
(\Lambda_{A_1}\otimes\Lambda_{B_2})(|\omega\rangle\langle\omega|)
=(\Lambda_{A_1}\otimes\Lambda_{B_2})(\omega_1\otimes\omega_2).
\label{eof:conc-logical-product}
\end{equation}
Linear invertibility forces
$|\omega\rangle\langle\omega|=\omega_1\otimes\omega_2$,
contradicting $r=2$. The inverse is used only as a linear
map, with no assumption that it is a physical channel.
Thus $r=1$, and the global state is a product across $A_1B_1\mid A_2B_2$.
The other matching is equivalent.

Conversely, for a product of two pure pairs with concurrences $u$ and $v$,
one has $y=u^2+v^2$, $P=(1-u^2/2)(1-v^2/2)$, and
$\ell=u^2v^2/16$. Thus equality holds, and whenever $uv>0$
a coefficient smaller than $8$ fails.
This completes the proof of Lemma~\ref{eof:concurrence-lemma}, including its equality classification for $\ell>0$;
no such classification is asserted for the degenerate case
$\ell=0$.
\end{proof}

{The equal-weight four-qubit concurrence relation of Zhu
\textit{et al.}~\cite[Theorem~3]{ZhuLiJostFei2017} bounds the sum of
squared cross-pair concurrences by $4(1-\operatorname{Tr}\rho_A^2)$.
By the arithmetic--geometric mean inequality,
Eq.~\eqref{eof:global-budget-unrestricted} sharpens this to
$\tfrac{8}{3}(1-\operatorname{Tr}\rho_A^2)$.}
\endgroup

\begingroup
\readingcolor

\subsection[Convex allocation lemma]{Convex allocation lemma}
\eofnew{The following lemma is used in the proofs of
Theorems~\ref{ext:theorem} and \ref{eof:uniform-theorem} and in the
paired-state argument in Sec.~\ref{app:orbit-proof}.}

\begin{lemma}
\label{eof:allocation}
Let $\varphi:[0,1]\to\mathbb R$ be convex, with $\varphi(0)=0$.
For $z_1,\ldots,z_m\in[0,1]$ and
$\sum_i z_i=s$, put $k=\lfloor s\rfloor$ and $r=s-k$. Then
\begin{equation}
 \sum_{i=1}^{m}\varphi(z_i)\le k \varphi(1)+\varphi(r).
 \label{eof:allocation-bound}
\end{equation}
If $\varphi$ is strictly convex and $s<m$, equality holds precisely,
up to permutation, for
\begin{equation}
 (z_1,\ldots,z_m)
 =(\underbrace{1,\ldots,1}_{k},r,0,\ldots,0).
 \label{eof:allocation-vector}
\end{equation}
At $s=m$, every entry is one. In particular, $\varphi(z)=z^\alpha$
with $\alpha>1$ gives $\sum_i z_i^\alpha\le k+r^\alpha$.
\end{lemma}

\begin{proof}
Suppose that two entries obey $0<a\le b<1$. Keep their sum fixed and set
\begin{equation}
 (a,b)\longmapsto(a-\delta,b+\delta),
 \quad \delta=\min\{a,1-b\}>0.
 \label{eof:transfer}
\end{equation}
Put $u=a-\delta$, $v=b+\delta$, and
$\theta=\delta/(b-a+2\delta)\in(0,1/2]$. Then
$a=(1-\theta)u+\theta v$ and $b=\theta u+(1-\theta)v$.
Adding the two convexity inequalities gives
\begin{equation}
 \varphi(a)+\varphi(b)\le \varphi(u)+\varphi(v).
 \label{eof:transfer-convexity}
\end{equation}
The transfer therefore does not decrease the objective and makes
at least one entry zero or one. Iterating leaves at most one entry
in $(0,1)$. The fixed sum determines the vector in
Eq.~\eqref{eof:allocation-vector}, whose value is $k \varphi(1)+\varphi(r)$.
Integer $s<m$ has residual entry zero, and $s=m$ forces all entries
to be one. If $\varphi$ is strictly convex, both convexity inequalities
are strict whenever two entries lie in $(0,1)$. This proves the
stated equality classification.
\end{proof}

\subsection[Spectral entropy bound]{Spectral entropy bound}

For a normalized four-qubit pure state across
$A=A_1A_2$ and $B=B_1B_2$, write
\[
 P=\operatorname{Tr}\rho_A^2,\qquad
 Q=\sum_{i,j=1}^{2}\mathcal C_{A_iB_j}^2,\qquad
 \mathcal E=S(\rho_A),
\]
and set $U=2(1-P)+8\sqrt{\det\rho_A}$.
For brevity, use
$Y_\alpha=\sum_{i,j=1}^{2}{\Eform(\rho_{A_iB_j})}^{\alpha}$
throughout this section.
Lemma~\ref{eof:concurrence-lemma} gives $Q\le U$ without
rank, support, Schmidt-basis, or separability restrictions.

\begin{lemma}
\label{eof:global-entropy-lemma}
Let $\lambda_1,\ldots,\lambda_4\ge0$ sum to one. Write
$H(\lambda)=-\sum_j\lambda_j\log_2\lambda_j$ and
$h(p)=-p\log_2p-(1-p)\log_2(1-p)$, with $0\log_2 0=0$.
Set
\begin{align*}
 U&=2\left(1-\sum_{j=1}^4\lambda_j^2\right)
       +8\sqrt{\lambda_1\lambda_2\lambda_3\lambda_4},\\
 f(t)&=h\!\left(\frac{1+\sqrt{1-t}}2\right),\quad0\le t\le1.
\end{align*}
Then $0\le U\le2$ and
\[
 H(\lambda)\ge f(\min\{U,1\})+f(\max\{U-1,0\}).
\]
\end{lemma}
\begin{proof}
Write $r=\lambda_1+\lambda_2$, $q=1-r$, and
$z=\sqrt{\lambda_1\lambda_2}+\sqrt{\lambda_3\lambda_4}$.
Define $x=4rq$ and $y=4z^2$. Since $z\le(r+q)/2=1/2$,
$x,y\in[0,1]$. Direct expansion gives $x+y=U$.
Zero-weight conditional terms below are omitted, or obtained by continuity.
The Shannon chain rule is
\[
 H(\lambda)=h(r)+r h(\lambda_1/r)+q h(\lambda_3/q).
\]
The function $c\mapsto f(c^2)$ is strictly convex on $[0,1]$.
For $0<c<1$, putting $s=\sqrt{1-c^2}$ gives
\[
 \frac{\mathrm d^2}{\mathrm dc^2}f(c^2)
 =\frac{\operatorname{artanh}(s)-s}{s^3\ln2}>0.
\]
Thus Jensen's inequality, with
$c_1=2\sqrt{\lambda_1\lambda_2}/r$ and
$c_2=2\sqrt{\lambda_3\lambda_4}/q$, yields
\[
 H(\lambda)\ge f(x)+f\bigl((rc_1+qc_2)^2\bigr)=f(x)+f(y).
\]
The function $f$ is increasing and concave on $[0,1]$.
Consequently the minimum of $f(x)+f(U-x)$ on
$\max(0,U-1)\le x\le\min(1,U)$ occurs at an endpoint.
This gives the claimed inequality. Spectra $(p,1-p,0,0)$
attain the lower branch, and spectra $(a,a,b,b)$, $2a+2b=1$,
attain the upper branch. These constructions establish sharpness;
no exhaustive equality classification is required here.
\end{proof}

{Define \(L(u)=f(u)\) for \(0\le u\le1\) and
\(L(u)=1+f(u-1)\) for \(1\le u\le2\). The spectral entropy bound is
\(\mathcal E\ge L(U)\). Since \(L\) is strictly increasing with
\(L(1)=1\), \(\mathcal E\le1\) implies \(Q\le U\le1\).
For \(\alpha\ge\alpha_{\mathrm W}\), Wootters' formula and repeated use of
Eq.~\eqref{eof:optimal-scalar-superadditivity} give
\[
 Y_\alpha=\sum_{i,j=1}^{2} f(\mathcal C_{A_iB_j}^{2})^\alpha
 \le f(Q)^\alpha\le f(U)^\alpha=L(U)^\alpha\le \mathcal E^\alpha.
\]
At \(\mathcal E=2\), \(\rho_A=I_4/4\), so
Theorem~\ref{eof:focal-theorem} bounds each focal sum by one, giving
\(Y_\alpha\le2\) for \(\alpha\ge\alpha_{\mathrm W}\).}

\endgroup

\begingroup
\subsection[Sharp boundary above one ebit]{{Sharp boundary above one ebit}}
\label{app:sharp-focal}
{Take \(p=\alpha_{\mathrm W}\) and \(1<\mathcal E<2\).
Write \(t_{ij}=\mathcal C_{A_iB_j}^2\),
\(e_{ij}=\Eform(\rho_{A_iB_j})=f(t_{ij})\), \(F(t)=f(t)^p\),
so \(G^{(p)}(\mathcal E)=1+(\mathcal E-1)^p\).
If \(Q\le1\), Lemma~\ref{eof:optimal-scalar-lemma} gives
\(Y_p\le F(Q)\le1<G^{(p)}(\mathcal E)\). Hence we may take \(Q>1\).}

\paragraph{At most two entangled cross pairs.}
{In this case, \(Q>1\) requires two positive tangles on disjoint
pairs by the CKW inequality. Relabel those pairs \(A_1B_1,A_2B_2\).}
Theorem~1 of Ref.~\cite{DongStrongEOF}, with the other two qubits as
the remainder, gives
\[
 e_{11}+e_{22}\le\mathcal E.
\]
Since \(0\le e_{ij}\le1\), Lemma~\ref{eof:allocation} gives
\(e_{11}^{p}+e_{22}^{p}\le1+(\mathcal E-1)^p\).
Strict convexity requires one EOF to be 1 and the other to be
\(\mathcal E-1\) at equality. Unit two-qubit EOF requires a pure
maximally entangled pair. Indeed, any two-dimensional two-qubit
subspace contains a product vector (the determinant of a matrix
pencil has a projective root). If the marginal had rank at least two,
such a vector could enter an ensemble with positive weight.
A pure Bell marginal factors from the remaining pure pair.

\paragraph{Three or four entangled cross pairs.}
Write \(S_L=2(1-P)\), \(\ell=\sqrt{\det\rho_A}\) and
\(V=S_L+c\ell\), where \(c=277/50\). We first show that \(Q\le V\)
on these two classes. Use the notation of Sec.~\ref{app:concurrence-lemma}
and set \(H=|h|\), \(x=|e_X|\), \(u=|e_Z|\), \(a=|M|\), \(b=|N|\).
For three positive concurrences take \(X\) to be the matching with
both pairs entangled. With \(k=4\sqrt3\) and \(b_Z=|h^2-2e_Z|\),
Eqs.~\eqref{eof:conc-zero-edge}--\eqref{eof:conc-F-bound} imply
\(\mathcal D\ge2\max(x,ka)+\max(u,kb)+b_Z\).
Since \(H^2\le2u+b_Z\) and \(|u-x|\le6\ell\), we have both
\(H^2-\mathcal D\le6\ell-ka\) and \(H^2-\mathcal D\le12\ell-kb\).
Averaging and using \(a+b\ge\ell\) gives
\(Q\le S_L+(9-2\sqrt3)\ell\) by Eq.~\eqref{eof:conc-budget}.

For four positive concurrences it suffices to consider \(Q>S_L\).
Equation~\eqref{eof:conc-small-deficit} gives \(0<\mathcal D<Q\).
Put \(m_0=\min(a,b)\), \(r_i=d_i-|e_{I_i}|\) for each of the four
cross pairs, and \(R=\sum_i r_i=\mathcal D-2(x+u)\). Denote by
\(v_i\) the sum of the three smaller spin-flip roots on pair \(i\),
and by \(C_i\) its concurrence. Then \(C_i v_i\le r_i\) by
Eq.~\eqref{eof:conc-positive-edge-intermediate}. The product of the
four roots gives, for \(m_0>0\),
\[
 m_0^2\le(C_i+v_i)(v_i/3)^3
       \le\frac{r_i^3(C_i^2+r_i)}{27 C_i^4}.
\]
Solving for \(C_i^2\) bounds it by
\(J(r_i)=r_i^2(r_i+\sqrt{r_i^2+108m_0^2})/(54m_0^2)\).
Since \(J(r)/r\) increases, \(Q\le J(R)\).
If \(R\le8m_0\), then \(Q\le64(4+\sqrt{43})m_0/27
<16\sqrt3\,m_0\le\mathcal D\), a contradiction. If \(m_0=0\),
some \(d_i>0\), which requires \(v_i>0\) and hence \(r_i>0\).
Thus \(R>8m_0\) in both cases. Equation~\eqref{eof:conc-matching-identities}
now yields \(Q-S_L=H^2-\mathcal D<4(a+b)-8m_0\le4\ell\).
Both concurrence bounds imply \(Q\le V\le1477/800\), using
\(P\ge1/4\) and \(\ell\le1/16\).

\paragraph{Converting the concurrence estimates to EOF.}
\begingroup
Let \(K=251/250\) and \(D(t)=t-F(t)\). The scalar estimates used below
are proved in Sec.~\ref{app:sharp-certificate}. All terminating decimals
in these estimates denote exact rationals.
\begin{align}
 F(t)&\le Kt &&(0\le t\le1),\label{cert:ratio}\\
 D(t)&\ge0 &&(0\le t\le0.5),\nonumber\\
 D(t)&>-0.0025 &&(0.5\le t\le1),\nonumber\\
 D(t)&>0.0055 &&(0.025\le t\le0.26),\label{cert:deficit}\\
 D(t)&>0.0033 &&(0.26\le t\le0.34),\nonumber\\
 D(t)&>0.0026 &&(0.26\le t\le11/30),\nonumber\\
 D(t)&>0.0013 &&(0.26\le t\le0.42),\nonumber\\
 F'(t)&\le F'(1) &&(0<t\le0.075),\label{cert:slope}\\
 F'(t)&\ge F'(1) &&(3/8\le t\le1),\nonumber\\
 V-0.003&<G^{(p)}(\mathcal E) &&(1<V\le1.1),\label{cert:low}\\
 KV&<G^{(p)}(\mathcal E) &&(1.1\le V\le1477/800),\label{cert:high}\\
 1.1K&<G^{(p)}(2f(0.5)),\label{cert:large-disjoint}\\
 Kq&<G^{(p)}(f(0.26)+f(q-0.31)) &&(1\le q\le1.1).\label{cert:disjoint}
\end{align}
If \(V\ge1.1\), then \(Y_p\le KQ\le KV<G^{(p)}(\mathcal E)\).
Take \(1<Q\le V\le1.1\), and sort the four tangles as
\(a\ge b\ge b'\ge d\). If two exceed \(1/2\), CKW makes their pairs
disjoint. Then \(\mathcal E\ge2f(0.5)\) by the disjoint-pair inequality,
and \(Y_p\le1.1K<G^{(p)}(\mathcal E)\). Otherwise at most one tangle can have
negative \(D\).

If any tangle belongs to \([0.025,0.26]\), the sum of the four deficits
exceeds \(0.0055-0.0025=0.003\). With no tangle in that interval,
suppose at least three exceed \(0.26\). If \(a>0.5\), then \(b,b'\le0.34\)
and the total deficit exceeds \(2(0.0033)-0.0025>0.003\).
If \(a\le0.5\), then \(b\le(1.1-0.26)/2=0.42\) and \(b'\le11/30\),
so the total deficit exceeds \(0.0013+0.0026>0.003\).
In all these cases \(Y_p=Q-\sum_{ij}D(t_{ij})<V-0.003<G^{(p)}(\mathcal E)\).

It remains to consider one or two tangles above \(0.26\), with all
others below \(0.025\). At least one must exceed \(0.26\) since \(Q>1\).
If the two larger tangles are on disjoint pairs, \(a+b\ge Q-0.05\).
Their EOFs give
\[
 \mathcal E\ge f(a)+f(b)\ge f(0.26)+f(a+b-0.26)
 \ge f(0.26)+f(Q-0.31).
\]
The middle inequality uses concavity of \(f\) at fixed \(a+b\) and
the allowed interval \([0.26,a+b-0.26]\subset[0,1]\).
Equation~\eqref{cert:disjoint} gives \(Y_p\le KQ<G^{(p)}(\mathcal E)\).

If there is one larger tangle or two on pairs sharing a qubit, let
\(s\) be the sum of the larger tangles and \(w=Q-s\) the sum of the
others. CKW gives \(s\le1\), and \(w\le0.075\) gives \(s>0.925\).
Lemma~\ref{eof:optimal-scalar-lemma} gives \(Y_p\le F(s)+F(w)\).
By Eq.~\eqref{cert:slope}, shifting \(1-s\) from \(w\) to \(s\)
cannot decrease this sum. Hence \(Y_p\le1+F(Q-1)\).
Here \(\mathcal E>1+f(Q-1)\). For \(\ell>0\) this follows from
\(U>V\ge Q\). If \(\ell=0\), \(S_L\ge Q>1\) implies that
\(\rho_A\) has rank three. In the proof of
Lemma~\ref{eof:global-entropy-lemma}, order the eigenvalues with
\(\lambda_4=0\). Both block weights are positive, the two conditional
concurrences are distinct, and \(c\mapsto f(c^2)\) is strictly convex.
The Jensen step is therefore strict, giving
\(\mathcal E>L(U)\ge1+f(Q-1)\).
Thus \(Y_p<G^{(p)}(\mathcal E)\) whenever three or four cross pairs are
entangled in the open high-EOF interval.
\endgroup

For \(\alpha\ge p\), apply Lemma~\ref{eof:allocation} to the entries
\(e_{ij}^p\in[0,1]\) with the increasing convex function
\(z^{\alpha/p}\). A sum bound \(k+r^p\), \(k=\lfloor\mathcal E\rfloor\),
\(r=\mathcal E-k\), becomes \(k+r^\alpha\). The allocated maximum is
strictly increasing with the sum, so strictness at \(p\) persists.
{A cross-cut Bell pair and a pure cross-cut pair of EOF \(\mathcal E-1\) attain equality.}
This proves both the bound and the characterization of its maximizers
for \(1<\mathcal E<2\).

{For optimality, place the focal qubit of the state in
Eq.~\eqref{eof:focal-test-state} and a spectator on \(A\), with the
other two qubits on \(B\). The resulting four-qubit state
\(\lvert\psi_0\rangle\) has \(\mathcal E=1\) and
\(Y_\alpha=2f(1/2)^\alpha>1\) for \(0<\alpha<\alpha_{\mathrm W}\).
In the order \(A_1A_2\mid B_1B_2\), perturb it to
\(\sqrt{1-\epsilon}\lvert\psi_0\rangle+
\sqrt{\epsilon}\lvert01\rangle_A\lvert11\rangle_B\).
The nonzero Schmidt probabilities are
\((1-\epsilon)/2,(1-\epsilon)/2,\epsilon\), so
\(\mathcal E=1-\epsilon+h(\epsilon)\) is strictly between one and two
for sufficiently small positive \(\epsilon\). For each fixed
\(0<\alpha<\alpha_{\mathrm W}\), continuity preserves the violation.}

\eofnew{Figure~\ref{fig:four-qubit-sharp-bound} shows the two branches
of Eq.~\eqref{eof:envelope} at the optimal exponent.}
\begin{figure}[!htb]
 \centering
 \includegraphics[width=0.48\linewidth]{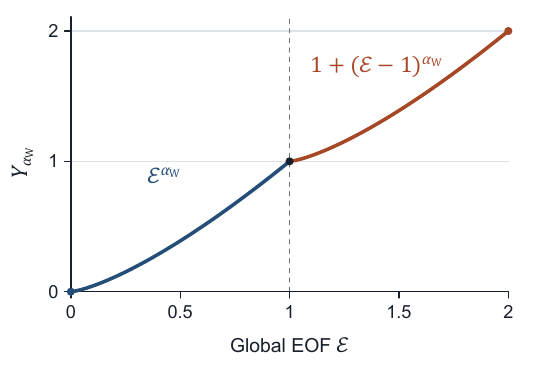}
 \caption{\eofnew{Sharp four-qubit boundary at \(\alpha=\alpha_{\mathrm W}\),
 with \(Y_{\alpha_{\mathrm W}}\) the cross-pair sum in Eq.~\eqref{ext:eof}.}}
 \label{fig:four-qubit-sharp-bound}
\end{figure}

\subsection[Exact scalar and interval checks]{{Exact scalar and interval checks}}
\label{app:sharp-certificate}
\begingroup
For \(F=f^p\), the sign of \(F''\) is the sign of \(p-1-R\), where
\(R=-ff''/(f')^2=g/\eta\) increases by Sec.~\ref{app:focal-scalar}.
Thus \(F'\) increases up to its maximum and decreases thereafter.
We use the bracket \(1.360802<p<1.360803\), certified by comparing
\(2f(1/2)^\alpha\) to one at the two endpoints.
The point check \(F'(0.5)>1\), with \(F(0.5)=0.5\) and decreasing
\(\eta=tf'/f\), gives \(p\eta(t)>1\) and hence
\(F(t)/t\le1\) on \(0<t\le0.5\).
On \([0.5,1]\) use concavity of \(F\) from Sec.~\ref{app:focal-scalar}.
The tangent lines at \(0.7\) and \(0.75\) lie below \(Kt\) and
\(t+0.0025\), respectively, as follows by checking both endpoints
of the interval. The slopes at \(0.26\) and \(0.42\) exceed one.
The shape of \(F'\) then puts the minimum of \(D\) on \([0.025,0.26]\)
at an endpoint and makes \(D\) decrease on \([0.26,0.42]\).
The stated numerical deficit bounds follow by evaluating the relevant
endpoints. Finally \(R(0.075)<p-1\) and \(F'(0.075)<F'(1)\)
give the small-argument slope estimate, while concavity gives the
large-argument one. These comparisons use ten interior points and
outward rational enclosures. For \(0<t<1\), set \(z=\sqrt{1-t}\) and
\(\xi=\operatorname{artanh}z\). The formulas used are
\(f'=\xi/(2z\ln2)\), \(F'=pFf'/f\), and
\(R=(f\ln2)(z/t-\xi)/(z\xi^2)\).
\endgroup

To bound entropy at fixed \(S_L=s\), put \(P_s=1-s/2\) and
\(n=\lceil1/P_s\rceil\). The minimum entropy is
\[
 H_{\min}(s)=h(v)+(1-v)\log_2(n-1),\qquad
 v=\frac{1-\sqrt{(n-1)(nP_s-1)}}{n},
\]
where \(h\) is the binary entropy and endpoints use continuous limits.
On the positive support of a minimizer the Lagrange equations have
at most two distinct positive solutions. If a smaller mass \(b\)
were repeated in the presence of a larger mass \(a\), the tangent
variation increasing one \(b\) and decreasing the other would have
negative constrained second variation, since
\(-1/b+\ln(a/b)/(a-b)<0\). Thus there is at most one smaller mass.
The feasible purity interval fixes the support size \(n\), with equal
masses at the joins. This yields the formula, increasing in \(s\)
on each interval and continuous at the joins.

\begingroup
For each rational cell \([a,b]\) covering \(V\), choose a
rational split \(s\in(1,3/2)\). For \(S_L\ge s\) use
\(\mathcal E\ge H_{\min}(s)\). For \(S_L\le s\),
\(U=[8V-(8-c)S_L]/c\ge u=[8a-(8-c)s]/c\), so
\(\mathcal E\ge L(u)\). Put \(e=\min\{H_{\min}(s),L(u)\}\).
The verifier checks \(1<u<2\), \(1<e<2\), and
\[
 \frac{1361}{1000}\ln(e-1)>
 \begin{cases}
 \ln(Kb-1), & [a,b]\subset[1.1,1477/800],\\
 \ln(b-1-0.003), & [a,b]\subset[1.003,1.1].
 \end{cases}
\]
The left side is a lower bound on \(p\ln(e-1)\) because \(p<1361/1000\).
The two domains use 66 and 95 closed cells, respectively.
For \(1<V\le1.003\), use \(G^{(p)}(\mathcal E)>1\).
Equation~\eqref{cert:disjoint} uses four closed cells, evaluating the
increasing entropy expression at each left endpoint and \(Kq\) at
each right endpoint. Equation~\eqref{cert:large-disjoint} is a single
fixed-argument comparison.

The verification scripts are available in Ref.~\cite{EOFIntervalCertificates2026}.
Cell bisection covers the full specified domains. Floating-point estimates
only propose rational split points or enclosing bounds. All accepted
inequalities use integer square roots and outward bounds on logarithms
obtained from the positive \(\operatorname{artanh}\) series with an
explicit remainder bound.
\endgroup
\endgroup

\begingroup
\readingcolor
\subsection{Stability of the four-qubit maximizers above one ebit}
\label{app:four-stability}
Fix the global EOF \(s=\mathcal E=1+r\), with \(0<r<1\), of a pure
state \(|\psi\rangle\) across \(A_1A_2\mid B_1B_2\). Let \(\mathcal M_s\)
be the set of all products of a Bell pair and a pure pair of EOF \(r\)
across the cut, allowing either pairing, either choice of Bell pair,
and arbitrary single-qubit unitaries. For fixed
\(\alpha\ge\alpha_{\mathrm W}\), define the deficit and the best squared
overlap with a maximizer by
\[
 \Delta_\alpha=1+r^\alpha-Y_\alpha(\psi),\qquad
 \mathcal F_s(\psi)=\max_{|\phi\rangle\in\mathcal M_s}
             |\langle\phi|\psi\rangle|^2 .
\]
As \(\Delta_\alpha\to0\),
\begin{equation}
 1-\mathcal F_s(\psi)\le
 \frac{\ln 2}{\alpha(1-r^{\alpha-1})}\,\Delta_\alpha
 +O(\Delta_\alpha^2).
 \label{eof:four-stability}
\end{equation}
For finite deficits, Eq.~\eqref{eof:four-fidelity} below applies whenever
exactly two disjoint pairs are entangled and \(Y_\alpha>2(s/2)^\alpha\).

\begin{proof}
At every maximizer, each of the two unpaired cross marginals is a
product of full-rank qubit states. Its partial transpose is positive
definite, so both marginals remain separable in a neighborhood of
the maximizer~\cite{Horodecki1996Separability}. The two paired
marginals remain entangled by continuity. These neighborhoods cover
\(\mathcal M_s\). On their complement in the compact set of pure
states of EOF \(s\), the continuous deficit has a positive minimum
if the complement is nonempty, by Theorem~\ref{ext:theorem}.
Thus for sufficiently small deficit exactly two disjoint cross pairs
are entangled.

Denote their EOFs by \(a\ge b\). Since \(a+b\le s\)~\cite{DongStrongEOF},
for \(Y_\alpha>2(s/2)^\alpha\) we have \(a\ge a_0\), where
\[
 a_0^\alpha+(s-a_0)^\alpha=Y_\alpha,\qquad s/2<a_0\le1 .
\]
Indeed, \(a\le s/2\) would give \(Y_\alpha\le2(s/2)^\alpha\), and
\(u^\alpha+(s-u)^\alpha\) is strictly increasing on \([s/2,1]\).

Let \(c(e)=\sqrt{f^{-1}(e)}\) be the concurrence at two-qubit EOF
\(e\). For a two-qubit state of concurrence \(C\), the maximum
overlap probability with a Bell state lies between \(C\) and
\((1+C)/2\)~\cite{VerstraeteVerschelde2002}. Project the pair of EOF
\(a\) onto a Bell state attaining this maximum. Its probability
\(P_{\rm B}\) is at least \(P_0=c(a_0)\). The other pair is then in a
pure state \(|\chi\rangle\) with smaller Schmidt probability \(x\).
Before projection its marginal was
\(\sigma=P_{\rm B}|\chi\rangle\langle\chi|+(1-P_{\rm B})\tau\)
for some state \(\tau\).

Let \(t\in(0,1/2)\) satisfy \(h(t)=r\). Subadditivity on side \(A\)
gives entropy at least \(r\) for the remaining qubit there. Its
smaller eigenvalue is at least \(t\) and at most
\(P_{\rm B}x+1-P_{\rm B}\), by testing the smaller Schmidt vector of
\(|\chi\rangle\). Conversely, a Bell state in the Schmidt bases of
\(|\chi\rangle\) has overlap with \(\sigma\) at least
\(P_{\rm B}(1+2\sqrt{x(1-x)})/2\). This is at most
\((1+c(b))/2\), with \(b\le s-a_0\). Hence
\[
 x_-\le x\le x_+,\qquad
 x_-=\max\{0,1-(1-t)/P_0\},\quad
 x_+=\frac{1-\sqrt{1-v^2}}2,\quad
 v=\min\!\left\{1,\frac{c(s-a_0)+1-P_0}{P_0}\right\}.
\]
Choose the target pair of EOF \(r\) in the Schmidt bases of
\(|\chi\rangle\). Its product with the selected Bell state has squared
overlap \(P_{\rm B}(\sqrt{tx}+\sqrt{(1-t)(1-x)})^2\) with \(|\psi\rangle\).
Concavity of the overlap amplitude in \(x\)
gives the finite bound
\begin{equation}
 \mathcal F_s(\psi)\ge P_0\min_{u\in\{x_-,x_+\}}
 \left(\sqrt{tu}+\sqrt{(1-t)(1-u)}\right)^2 .
 \label{eof:four-fidelity}
\end{equation}
Expanding the equation for \(a_0\) gives
\(1-a_0=\Delta_\alpha/[\alpha(1-r^{\alpha-1})]+O(\Delta_\alpha^2)\).
Wootters' formula gives \(c'(1)=\ln2\), and \(x_\pm=t+O(1-a_0)\).
The squared overlap factor in Eq.~\eqref{eof:four-fidelity} has zero derivative at
\(u=t\), proving Eq.~\eqref{eof:four-stability}.
\end{proof}

\paragraph{Finite example.}
Take \(s=1.5\) and \(Y_2\ge1.24\). We first verify the two-pair
condition directly. If three or four pairs were entangled, the
notation and estimates of Sec.~\ref{app:sharp-focal} would give
\(Q\le V=(277U+123S_L)/400\). Lemma~\ref{eof:global-entropy-lemma}
and \(f(0.4)>0.5\) imply \(U<1.4\), while
\(-\log_2\operatorname{Tr}\rho_A^2\le s\) gives
\(S_L\le2(1-2^{-s})<1.3\). Thus, for \(p=\alpha_{\mathrm W}\),
Eq.~\eqref{cert:ratio} gives \(Y_p\le(251/250)Q<1+3/8\).
Lemma~\ref{eof:allocation} would imply
\(Y_2\le1+(3/8)^{2/p}<1.24\). One pair or two pairs sharing a
qubit give \(Y_2\le1\) by Theorem~\ref{eof:focal-theorem}.
Hence exactly two disjoint pairs are entangled.

At \(Y_2=1.24\) the lower bound on \(a\) is
\(a_0=(1.5+\sqrt{0.23})/2\), which remains valid for larger sums.
Inverting the binary entropy gives \(0.1100<t<0.1101\),
\(P_0>0.9929\), and \(c(1.5-a_0)<0.6343\). These imply
\(0.1036<x<0.1184\). Evaluating the squared overlap at the four
corners of these intervals for \(t,x\) in Eq.~\eqref{eof:four-fidelity}
gives \(\mathcal F_{1.5}(\psi)>0.9927\).
\par
\endgroup

\begingroup
\readingcolor
\fontsize{10.95}{13.2}\selectfont
\section{Proof of Theorem~\ref{eof:uniform-theorem}}
\label{app:uniform-eof}

Write \(s=\Eform(\rho_{A\mid B})\), \(x_{ij}=C^2(\rho_{A_iB_j})\), and
\(f(x)=h((1-\sqrt{1-x})/2)\). By Wootters' formula,
\(e_{ij}=\Eform(\rho_{A_iB_j})=f(x_{ij})\).
We prove \(Y\le G(s)\) at the square power, with
\(F=f^2\), \(Y=\sum_{ij}F(x_{ij})\), and \(G=G^{(2)}\).
All arguments apply to pure and mixed states. By
focal squared-concurrence monogamy~\cite{OsborneVerstraete2006},
the sum of \(x_{ij}\) incident to a qubit is at most one.
We use the two-qubit-factor strong superadditivity
of Ref.~\cite{DongStrongEOF}, which implies
\begin{equation}
 s\ge f(x_{ij})+\Eform(\rho_{A\setminus A_i\mid B\setminus B_j}).
 \label{eof:square-pair-removal}
\end{equation}
Here the last term is the EOF of the marginal after tracing out the selected pair.

\subsection{EOF loss on tracing out a qubit}\label{app:square-deletion}
Represent the cross-cut pairs as edges between the qubits of the two registers. At a qubit let \(a\) be the largest incident \(x_{ij}\), \(Q\) the sum of all incident \(x_{ij}\), and \(y\) the sum of their squared EOFs. Use zeros for empty sets. Put \(X(s)=f^{-1}(\min(s,1))\), \(D(Q)=1-\sqrt{1-Q}\). If \(s'\) is the EOF after discarding this one vertex, then
\begin{align}
 s-s'&\ge\mathcal L(s,\sqrt a),\qquad
 \mathcal L(s,c)=\min(s,1)-f(X(s)-c^2),\label{eof:square-single}\\
 s-s'&\ge D(Q),\qquad s\ge f(Q).\label{eof:square-row}
\end{align}
We take the EOF to be zero for an empty side. The first estimate uses the strongest incident pair. The second uses the squared concurrences of all incident pairs.

\smallskip
\textit{Loss from the sum of squared concurrences.}
Let the selected qubit be \(b\), the opposite register \(A\) and the others on its side \(R\). Write \(c(A:b)\) for the convex roof of \(2\sqrt{\det\rho_b}\) on \(A:b\). By focal squared-concurrence monogamy~\cite{OsborneVerstraete2006} on each pure component, pair concurrence convexity and the Euclidean triangle inequality, \(c(A:b)\ge\sqrt Q\). The increasing convex function \(c\mapsto f(c^2)\), Jensen's inequality and local monotonicity give \(s\ge f(Q)\).

For pure input measure \(b\) in any basis giving equiprobable outcomes. Write the input as \((|0\rangle u+|1\rangle v)/\sqrt2\) for unit vectors on \(AR\), with coefficient matrices \(U,V\) having rows on \(A\). The conditional states on \(A\) have root fidelity \(\mathcal F=\|U^\dagger V\|_1\). Choose the column basis diagonalizing a unitary maximizing the trace-norm dual pairing with \(U^\dagger V\). The sum of moduli of the diagonal entries then equals \(\mathcal F\), by the triangle inequality and diagonal phase optimization. Denote the new columns by \(u_l,v_l\). The corresponding ensemble on \(Ab\) gives
\[
 c(A:b)\le\sum_l\sqrt{\|u_l\|^2\|v_l\|^2-|\langle u_l,v_l\rangle|^2}
 \le\sqrt{1-\mathcal F^2},
\]
by the Euclidean triangle inequality and Cauchy--Schwarz.

A fidelity-attaining measurement on \(A\) gives probability lists \(P,T\) with \(\sum_j\sqrt{P_jT_j}=\mathcal F\). For invertible conditional states \(\rho,\sigma\), measure in an eigenbasis of the positive solution of \(H\rho H=\sigma\). Singular inputs follow by continuity. The classical conditional entropy of the binary outcome is at most \(\mathcal F\), using \(h_2(t)\le2\sqrt{t(1-t)}\) at each posterior. Thus the Holevo information is at least \(1-\mathcal F\ge D(Q)\). The conditional pure-state ensemble of the retained system has mean entanglement at least its EOF, so the Holevo information lower bounds \(s-s'\). The mixed case follows by Jensen, since \(D\) is convex increasing, \(Q\) convex, and the retained EOF convex.
\subsubsection{A binary ensemble with fixed average entropy}
Consider a binary ensemble of density matrices \(\rho_0,\rho_1\) with probabilities \(q,1-q\), average \(\rho\) and \(u=S(\rho)\). Write \(d=\sqrt{q(1-q)}\|\rho_0-\rho_1\|_1\), where \(\|\cdot\|_1\) is the trace norm without a factor \(1/2\). Its Holevo information satisfies
\begin{equation}
 d^2\le X(u),\qquad
 S(\rho)-qS(\rho_0)-(1-q)S(\rho_1)\ge \mathcal L(u,d). \label{eof:square-holevo}
\end{equation}

For a qubit average with Bloch vector \(r\), \(S(\rho)=f(1-\|r\|^2)\). The identity
\[
 q(1-\|r_0\|^2)+(1-q)(1-\|r_1\|^2)=1-\|r\|^2-d^2
\]
and concavity of \(f\) prove \eqref{eof:square-holevo}. In general let \(P\) be the positive spectral projector of \(\rho_0-\rho_1\) and \(Q=I-P\). Choose a unit eigenvector \(v\) of \(\rho\) for its largest eigenvalue \(\lambda\). Define an isometry into a qubit and an auxiliary space by
\[
 V=|0\rangle\otimes U_0P+|1\rangle\otimes U_1Q ,
\]
where \(U_0,U_1\) are isometries of the respective subspaces into the same auxiliary space. Map the normalized nonzero components \(Pv,Qv\) to the same auxiliary unit vector. After tracing that space out, the induced qubit channel preserves the trace distance of the two states. Indeed a computational measurement still realizes the original optimal distinguishing measurement, and channels cannot increase trace distance.

The output average has largest eigenvalue at least \(\lambda\) since the image of \(v\) is a product vector. Its entropy \(u'\) satisfies \(u'\le\min(u,1)\). This is immediate if \(\lambda<1/2\), when \(u>1\). Otherwise use \(u'\le h_2(\lambda)\le u\). Holevo information cannot increase under the channel. The qubit result now gives \(d^2\le X(u')\le X(u)\) and information at least \(\mathcal L(u',d)\ge\mathcal L(u,d)\), as \(f(x)-f(x-d^2)\) decreases with \(x\).

\subsubsection{Measurement of the discarded qubit}\label{app:square-measurement}
For a two-qubit state with concurrence \(C>0\), the local-filter normal form
and the concurrence witness~\cite{VerstraeteDehaeneDeMoor2001,ParkEtAl2010Witness}
give a local basis on each qubit in which
\begin{equation}
 C=2|\rho_{01,10}|-2\sqrt{\rho_{00,00}\rho_{11,11}}.
 \label{eof:square-exposing}
\end{equation}
Indeed, the local-filter normal form pulls the Bell-diagonal witness back
to the partial transpose of a pure projector, with the product of the
two Schmidt coefficients fixed to \(1/2\). In its Schmidt bases,
optimizing the relative phase and the two diagonal witness terms at
fixed product upper bounds \(C\) by the expression above. Dephasing
with common local \(z\) rotations keeps the diagonal and the
\(01,10\) coherence. Wootters' formula gives the positive part of
the same expression on the dephased state. Since this local operation
cannot increase concurrence, the expression equals \(C\) in the
witness bases. The singular case follows by continuity and compactness
of the local bases.

For a physical pair \(a:b\), let \(a_0,\beta\) be its Bloch vectors and \(T\) its Pauli correlation matrix. Set \(\Gamma=T-a_0\beta^\top\), \(D=I-\beta\beta^\top\). For \(C=C(a:b)>0\), \(D\) is positive definite. Filtering the measured qubit gives
\begin{equation}
 \sigma_2(\Gamma D^{-1/2})\ge C . \label{eof:square-singular}
\end{equation}
The second singular value provides a whole plane of suitable measurement directions. This leaves enough freedom to equalize the two conditional entropies.
Filter \(b\) by \((2\rho_b)^{-1/2}\). The state has trace one, its new correlation matrix is \(\Gamma D^{-1/2}/\sqrt{1-\|\beta\|^2}\) in the eigenbasis of \(\rho_b\), and its new concurrence is \(C/\sqrt{1-\|\beta\|^2}\) by the determinant law. In the local bases of Eq.~\eqref{eof:square-exposing}, the transverse correlation block has singular values \(2\big||\rho_{10,01}|\pm|\rho_{00,11}|\big|\). Both are at least the filtered concurrence since \(|\rho_{00,11}|\le\sqrt{\rho_{00,00}\rho_{11,11}}\). Singular values cannot increase on taking a submatrix. This proves \eqref{eof:square-singular}.

For a pure state on \(A:bR\), measure \(b\) along a unit direction \(n\). The two conditional \(A\) states have weighted trace distance \(d\) as in \eqref{eof:square-holevo}. Partial trace to \(a\) gives
\[
 d^2\ge \frac{\|\Gamma n\|^2}{n^\top D n}.
\]
Take \(n\) in the image under \(D^{-1/2}\) of the two leading right singular vectors of \(\Gamma D^{-1/2}\). This makes the ratio at least \(C^2\). On the resulting great circle the difference of the two conditional entropies is continuous and changes sign under \(n\mapsto-n\). Choose a direction for which the difference is zero. Both pure branches then have entropy at most \(s-\mathcal L(s,C)\) by \eqref{eof:square-holevo}. Forgetting the outcome leaves the original reduced state, giving \eqref{eof:square-single} by convexity. When \(C=0\), monotonicity suffices.

\subsubsection{Extension to mixed states}
The function \(\mathcal L(s,c)\) is nondecreasing in \(c\) and jointly convex on the convex domain \(0\le c\le1,\ s\ge f(c^2)\). To check this for \(s<1\) write \(x=X(s)\), \(y=x-c^2\), \(B=f'\), \(A_*=-f''\). We have \(\mathcal L_{cc}=2B(y)+4c^2 A_*(y)>0\). The Hessian determinant is
\[
 \frac{2 B(y) A_*(x) A_*(y)}{B(x)^3}
 \left(\frac{B(x)}{A_*(x)}-\frac{B(y)}{A_*(y)}-2c^2\right).
\]
The parenthesis is nonnegative since \((B/A_*)'\ge2\), equivalently \(f'f'''\ge3(f'')^2\). In fact for \(u=1-x,\ b(u)=2\ln(2) f'(x)=\operatorname{arctanh}(\sqrt u)/\sqrt u\),
\[
 4u^2(1-u)^2\,[bb''-3(b')^2]=(3-u)b-3\ge0.
\]
The right side has zero constant and linear coefficients and coefficient \(4(k-1)/(4k^2-1)\) at \(u^k\) for \(k\ge2\). At \(s=1\) the left slope \(1-B(y)/B(1)\le0\) jumps to zero, and continuity covers the boundary. Thus \eqref{eof:square-single} extends by Jensen in an optimal pure ensemble, using convexity of the chosen pair concurrence and of the retained EOF.
\subsection{Global EOF up to one ebit}\label{app:square-low}
The elasticity \(\eta(x)=xf'(x)/f(x)\) decreases to \(1/(2\ln2)\). Indeed,
\(2\ln(2) f'(x)=\sum_{j\ge0}(1-x)^j/(2j+1)\).
Then \(-xf''/f'\) is a weighted mean of \(1/(2j+3)\) with these same weights, increasing to \(1/3\). Integrating \((xf')'=(1+xf''/f')f'\) proves the asserted decrease. Thus \(-ff''/(f')^2\le2\ln(2)/3<1\), which proves convexity of \(F\). In particular \(x\le f(x)\le\sqrt x\) by the endpoint chords.

For \(0<s\le1\) write \(X=X(s)\). By \eqref{eof:square-single} removing a leaf of a selected forest of edges decreases \(X\) by at least the squared concurrence of its selected edge. Untouched pair marginals persist, so every forest has total weight at most \(X\). Choose a vertex minimizing \(Q\) on both sides together. If \(Q=0\), delete it. Otherwise the two stars at its largest edge form a tree of weight at least \(2Q-a\). Hence
\[
 t=a/X,\qquad u=Q/X,\qquad 0<t\le u\le(1+t)/2.
\]
For \(1<\gamma\le2\eta(X)\), integration gives \(F(tX)/F(X)\le t^\gamma\). Thus \(y/s^2\le u t^{\gamma-1}\). By \eqref{eof:square-single} we have \((s'/s)^2\le(1-t)^\gamma\). Alternatively \eqref{eof:square-row} gives \(s-s'\ge uX/2\), hence \(1-(s'/s)^2\ge3uX/(4s)\) since \(uX\le s\). To prove \(y+(s')^2\le s^2\), either test suffices:
\begin{equation}
 t^{\gamma-1}\le3X/(4s),\qquad
 (1+t)/2\le t^{2-\gamma}\,[\gamma-(\gamma-1)t].\label{eof:square-low-test}
\end{equation}
For the second test use \((1-t)^{\gamma-1}\le1-(\gamma-1)t\). Its right side is concave and agrees with the left at 1. For each band, check \(\gamma\le2\eta(X_{\max})\) and both tests at \(t_0\), using \(s/X\le f(X_{\min})/X_{\min}\). The first test covers \(t\le t_0\), the second covers \(t\ge t_0\).
\begin{center}
\begin{tabular}{c|ccccc}
\(X_{\min}\)&\(1/2\)&\(1/4\)&\(1/10\)&\(1/40\)&\(1/1024\)\\
\(X_{\max}\)&1&\(1/2\)&\(1/4\)&\(1/10\)&\(1/40\)\\\hline
\(\gamma\)&1.44&1.49&1.54&1.60&1.67\\
\(t_0\)&.32&.25&.20&.14&.09
\end{tabular}
\end{center}
\textbf{Small \(X\).} Suppose \(0<X\le1/1024\). Put \(z=(1-\sqrt{1-X})/2\le X/2\) and \(L=1+\ln(1/z)>8.5\). We have \(s\ln2\le zL\) and
\[
 \eta(X)\ge\frac{(1-z)(L-1+\ln(1-z))}{(1-2z)L}
 \ge 1-\frac{1.005}{L}.
\]
The last estimate uses \(z\le1/2048\). Take \(\gamma=2-2.01/L\). If the first test in \eqref{eof:square-low-test} fails, then \(t^{\gamma-1}>3X/(4s)\ge1/L\), so
\[
 t^{2-\gamma}>L^{-2.01/(L-2.01)}\ge8.5^{-201/649}>1/2.
\]
Here \(\ln L/(L-2.01)\) decreases. Since \(\gamma>1.75\), this proves the second test for \(t\le1/3\). For \(t\ge1/3\) use the first column of the table, whose second test works whenever \(2\eta(X)\ge1.44\). This completes the first ebit by induction. The case \(s=0\) follows from \eqref{eof:square-row}.

\subsection{Small fractional parts and the case of one to two ebits}\label{app:square-one}
Take a counterexample of smallest total qubit count among all pure and mixed states. Write \(s=k+r>1\), \(k=\lfloor s\rfloor\), \(0\le r<1\). Define
\[
 H(a)=1-f(1-a),\quad d=\max\{D(Q),H(a)\},\quad
 \nu_r(l)=G(k+r)-G(k+r-l),\quad 0\le l\le s.
\]
Equations \eqref{eof:square-single}--\eqref{eof:square-row} imply a drop of at least \(d\) upon deletion. Minimality forces
\begin{equation}
 y>\nu_r(d),\qquad
 s\ge\sum_i d_i+\max_i g_i,\qquad g_i=f(Q_i)-d_i,\label{eof:square-minimal}
\end{equation}
where \(i\) labels all vertices on either one side, called rows. For the second inequality, keep any chosen row to the end and use \eqref{eof:square-row} on that row. Deleting the others does not change its pair marginals. A vertex with no positive edge is impossible. An isolated positive edge is also impossible since Ref.~\cite{DongStrongEOF} permits removing its endpoints at a drop of at least \(e=f(a)\), and \(G(s)-G(s-e)\ge e^2\) by convex allocation.

If \(0\le l\le1\), then \(\nu_r(l)=l(2r-l)\) for \(l\le r\), and \(1+r^2-(1+r-l)^2\) otherwise. It is increasing in \(l\), is at least \(rl\), and at fixed \(l\) is minimized at \(r=l\). Adding an integer to \(l\) adds the same integer to the drop whenever allowed.
\subsubsection{Using the EOF of a last remaining qubit}
For \(r\le.62\) no edge can have squared concurrence \(a\ge.96\). Indeed with \(e=f(a)\), removal of both endpoints loses at most \(e^2+2F(1-a)\) in score by focal monogamy and convexity. The EOF drop is at least \(e\) by Ref.~\cite{DongStrongEOF}, and
\[
 \nu_r(e)-e^2=2(1-e)(e-r)\ge 1.4(1-a)(.96-.62)\ge2F(1-a)
\]
by the tangent at one and \(F(.04)/.04<.7(.96-.62)\). For \(r\le.13\), the interval test in Sec.~\ref{app:square-rows} gives \(y_i\le.86d_i\) on all rows allowed by \eqref{eof:square-minimal}. Hence \(Y\le.86(k+r)<k\), for every \(k\ge1\).

Now let \(k=1,\ r\ge.13\) and suppose one side has at least three qubits. Take these as rows. With \(G=1+r^2\), seek \(\lambda>0\) such that
\begin{equation}
 3d_i\ge\lambda y_i,\qquad
 3d_i+g_i\ge\lambda y_i+s-\lambda G/3. \label{eof:square-one-first}
\end{equation}
If both inequalities hold for every row, sum the second inequality on any three rows and the first on the others. By \eqref{eof:square-minimal} the sum of the left sides is at most \(3s\), giving \(Y\le G\).

For every interval tested we can choose \(\lambda\) such that any row \(h\) possibly violating \eqref{eof:square-one-first} has \(d_h\ge r\). Delete it. Then the remaining EOF is at most \(s-d_h\le1\). For two distinct remaining rows \(i,j\), delete \(i\) next. Equation \eqref{eof:square-single} and the lower bound on row \(j\) give
\begin{equation}
 a_i+Q_j\le X(s-d_h). \label{eof:square-one-restrict}
\end{equation}
At least two rows remain. Thus uniform lower bounds on \(a_j,Q_j\) now constrain every other row from above. Within these restrictions the scalar check supplies \(\mu>0,\ 0\le\theta\le1\) such that
\begin{equation}
 \begin{aligned}
 2d_i&\ge\mu y_i,\\
 2d_i+(1-\theta)g_i&\ge
 \mu y_i+s-d_h-\theta g_h-\mu(G-y_h)/2 .
 \end{aligned} \label{eof:square-one-second}
\end{equation}
Apply the second inequality to any two remaining rows and the first to the others. The sum on the left is at most \(2(s-d_h-\theta g_h)\), by
\(\max_i g_i\ge\theta g_h+(1-\theta)\max_{i\ne h}g_i\), with the maximum on the left over the original rows. This proves \(Y\le G\).
\subsubsection{Closed-interval tests for the row bounds}\label{app:square-rows}
For a band \(l\le r\le u\), use \(s_+=1+u,\ G_-=1+l^2\) in the \(k=1\) tests. The minimum of \(\nu_r(d)\) for a given \(d\) is attained by clipping \(d\) to this band. If \(d\le.01\), then \(Q\le2d\), whence \(y\le100d F(.02)<.25d\). This suffices for the \(.86\) bound and excludes such a row when \(r\ge.13\), by \eqref{eof:square-minimal}.

For other rows put
\[
 A(d)=\min\{1-X(1-d),c\},\qquad B(d)=2d-d^2,
\]
where \(c=.96\) if \(u\le.62\), and 1 otherwise. We have
\(a\le A(d),\ Q/2\le A(d)\le Q\le B(d)\).
Indeed \(D(a)\le H(a)\le a\) and either \(a=H^{-1}(d)\) or \(Q=B(d)\). Capping at .96 preserves the conclusions. On each closed \(d\)-interval enclose \(A(d)\) by \([A_-,A_+]\) and \(B(d)\) from above by \(B_+\). Convex allocation gives
\[
 y\le F(A_+)+F(Q-A_-).
\]
For a lower bound \(\nu\) on \(\nu_r(d)\) require
\(Q\ge L=A_-+F^{-1}((\nu-F(A_+))_+)\).
Reject intervals where \(L>B_+\) or the score ceiling at \(B_+\) is at most \(\nu\). For any nonnegative weights \(v,w\) the resulting ceiling on \(vy-wf(Q)\) is convex in \(Q\). It suffices to test \(L,B_+\).

These tests give a uniform \(Q_{\min}\) and a lower bound \(a_{\min}\) from \(F(a)/a\ge y/Q>\nu/B_+\). For the second pass restrict \(a\le X(s-d_h)-Q_{\min}\) and \(Q\le X(s-d_h)-a_{\min}\) by \eqref{eof:square-one-restrict}. If the new cap \(x\) on \(a\) is below \(A_-\), then \(Q=B(d)\). Use \(F(x)+F((B_+-x)_+)\) when \(2x\ge B_+\), otherwise \(B_+F(x)/x\). At fixed \(\mu,\theta\) the two maxima for row \(h\) and for the remaining rows in \eqref{eof:square-one-second} can be bounded separately.

The integer check covers \([.13,1]\) by 133 bands of width .005, 23 of width .0025 and 118 of width .00125. It uses step .0005 or .0002 in \(d\), directed entropy and inverse lookups, and a finite search for the slopes. No particular slope has to be optimal.
\subsection{Four-qubit mixed states}\label{app:square-four}
If \(k=1\) and both sides contain fewer than three qubits, each must have two since \(s>1\). In this section only, let \(a\ge b\ge c\ge e\) denote the four EOFs. Write \(x_a=X(a)\), and similarly for the others. Theorem~\ref{ext:theorem} implies \(Y_q\le s\) at \(q=7/5\) by
convexity applied to an EOF-optimal pure-state ensemble. The concurrence
and spectral entropy bounds of Sec.~\ref{app:eof-unrestricted-four} give
\(s\ge f(T^2)\) below \(T=1\), and \(s\ge1+f(T^2-1)\) above \(T=1\),
for a pure four-qubit state, where \(T=(\sum_{ij}x_{ij})^{1/2}\).
For \(u=T^2-1\in[0,1]\), the binary entropy series gives
\[
 f(u)-u\ge \left(1-\frac1{2\ln2}\right)u(1-u),\qquad
 \frac{1+\sqrt2}{1+\sqrt{1+u}}-1\le \frac{1-u}{2(1+\sqrt2)} .
\]
It follows that \(1+f(T^2-1)\ge1+(1+\sqrt2)(T-1)\).
The function given by \(f(T^2)\) for \(T\le1\) and this line
for \(T\ge1\) is convex and increasing. In fact its left derivative
at one is \(1/\ln2<1+\sqrt2\). Convexity of concurrence, the
Euclidean triangle inequality, and Jensen's inequality in an
EOF-optimal ensemble give the same bound for mixed states.
For \(s=1+r\), the result is
\[
 \sum_{ij}x_{ij}\le T(r)=(1+\gamma r)^2,\qquad \gamma=\sqrt2-1 .
\]

For \(a\le.7\), \(Y\le a^{3/5}(1+r)\le1+r^2\) since \(\max(1+r)/(1+r^2)=(1+\sqrt2)/2\). A Bell pair is immediate by Ref.~\cite{DongStrongEOF}. Otherwise put
\[
 d=1-a,\quad y=1-b,\quad K=1.387,\quad H=Kd,\quad h=f(H),\quad J=F(H)/H.
\]
By the tangent to \(f\) at 1, \(x_a\ge1-Kd\). Thus each adjacent edge has weight at most \(H\), so \(c,e\le h\) regardless of which edge is opposite the first. When \(b>h\) the two largest edges are disjoint. By Ref.~\cite{DongStrongEOF},
\[
 r\ge r_0=b-d>0,\qquad 1+r_0^2-a^2-b^2=2dy.
\]
Then \(x_c+x_e\le T(r)-x_a-x_b\). At the lower endpoint \(r_0\),
\[
 T(r_0)-x_a-x_b\le U(d,y):=(d+y)[A+B(d+y)],\qquad A=.216,\quad B=.172,
\]
by \(K-4+2\sqrt2<A\) and \(\gamma^2<B\).

\textbf{Near a Bell pair.} On \(d\le.08\) we have \(h^2\le.44d\), improving to \(.15d\) for \(d\le.015\), by monotonicity of \(F(H)/H\) and endpoint checks. If \(b\le h\) then \(Y\le(1-d)^2+3h^2<1\). For \(d\le.015,\ b>h,\ y\ge.15\), we have \(c^2+e^2\le.30d\le2dy\). If \(d\le.015,\ y<.15\), we show that both remaining edges are separable.
Project the first pair onto a Bell vector with success probability \(P\ge\sqrt{x_a}>.9895\). Such a vector exists by the concurrence-exposing basis in Sec.~\ref{app:square-measurement}, where the phase-aligned Bell overlap is at least \(2|\rho_{01,10}|\ge C\). In a purification this changes the state by trace distance \(\sqrt{1-P}\) (half the trace norm). Each qubit of the second pair previously had minimum eigenvalue at least \((1-\sqrt{Ky})/2>.271\) by monogamy. After success it is at least \(.271-.0105\) since the average marginal is unchanged.

In the successful state an adjacent pair is a product with minimum eigenvalue at least \((.271-.0105)/2\), also after partial transpose. Any two-qubit pure projector after partial transpose has spectral diameter at most \((1+\sqrt2)/2<1.21\), by its Schmidt form. Its expectation on the original pair thus differs by at most \(1.21\sqrt{.0105}<(.271-.0105)/2\). This proves positivity of the original partial transpose and hence two-qubit separability~\cite{Horodecki1996Separability}.

\textbf{Middle region, \(.015\le d\le.08\).} We have covered \(b\le h\). If \(b>h,\ y\ge.44\), then \(2h^2\le.88d\le2dy\). Otherwise \(r_0\ge.48\). Define
\[
 P_H(v)=F(\min(H,v))+F(\min(H,(v-H)_+)).
\]
Convex allocation gives \(c^2+e^2\le P_H(U(d,y)+1.172(r-r_0))\) since \(T'\le4-2\sqrt2<1.172\). The function \(P_H\) is \(2/3\)-Lipschitz since \(H\le.111,\ f(.111)<.2\), and \(F'(.111)<2/3\) by \(f'(.111)\le\log_2(39)/(4\cdot.95)\). As \(1.172(2/3)<2r_0\), it suffices to check \(P_H(U(d,y))\le2dy\).

For fixed \(d\) let \(U(d,y_j)=jH,\ j=1,2\). We have \(U(d,d)<H\). The difference from \(2dy\) is convex on both \([d,y_1]\) and \([y_1,y_2]\) and decreases after \(y_2\). The three endpoint tests reduce to
\[
 F(U(d,d))\le 2d^2,\qquad
 U\left(d,\frac{jF(Kd)}{2d}\right)\le jKd,\quad j=1,2 .
\]
All three pass on 24 closed subintervals by evaluating increasing costs at their upper endpoints and budgets at their lower endpoints. The ratios \(F(Kd)/d\) are bounded from above using the upper endpoints as well.
\textbf{Outer region, \(.08\le d\le.30\).} Set \(B_0=.08+2d\). If \(b\le B_0\), then all three smaller EOFs are at most \(B_0\). With \(g=.30+.74 B_0\ge B_0^{3/5}\), the \(q\)-power input gives
\[
 Y-1-r^2\le (1-d)^2+g(qd+r)-1-r^2
 \le (1-d)^2+qdg+g^2/4-1<0 .
\]
The last quadratic is convex in \(d\), so checking its endpoints suffices. The linear majorant follows by maximizing \(x^{3/5}-.74x\) over \(x\ge0\).

If \(b>B_0\), the following scalar tests hold:
\[
 h\le B_0,\qquad BJ<1,\qquad .415J\le(.08+d)(1-BJ).
\]
Hence \(b>h\), \(r_0=b-d>.08+d\ge J\gamma/(1-J\gamma^2)\). By monotonicity of \(F(x)/x\),
\[
 c^2+e^2\le J[T(r)-x_a-x_b].
\]
The derivative of \(JT(r)-r^2\) is nonpositive for \(r\ge r_0\). Thus it suffices to check \(JU(d,y)\le2dy\), or equivalently
\[
 J(1+d/y)[A+B(d+y)]\le2d .
\]
The left side is convex in \(y\) on \([d,1]\) since it is a sum of a constant, a linear term and a positive multiple of \(1/y\). The two tests are
\[
 2J(A+2Bd)\le2d,\qquad J(1+d)[A+B(1+d)]\le2d .
\]
These two and the earlier three scalar inequalities pass on 12 closed subintervals, by the monotonicity of \(J,h\) and directed bounds on \(d\).

\subsection{Global EOF of at least two ebits}\label{app:square-high}
For the rest of the proof take \(s=k+r,\ k\ge2,\ .13\le r<1\). Choose the minimum \(m\) of \(Q\) over all vertices on both sides. We need a constraint linking this minimum to the other edges at a vertex. Consider an edge of weight \(x=C(b:c)^2>0\), and write
\[
 q=1-Q_b+x,\qquad m\le Q_c .
\]
Let \(w,t\) be the respective Bloch vectors, \(T\) their correlation matrix, \(\Gamma=T-wt^\top\) and \(M=1-\|t\|^2\). Neither marginal is pure. Measuring \(c\) along an arbitrary unit direction \(n\) gives mean squared conditional Bloch length on \(b\) equal to
\[
 \|w\|^2+\|\Gamma n\|^2/[1-(n^\top t)^2].
\]
Conditional focal monogamy for all the other partners of \(b\), and convexity of their squared concurrences, give
\[
 \|w\|^2+U\le q,\qquad U=\|\Gamma(I-tt^\top)^{-1/2}\|_{\rm op}^2,\qquad M\ge Q_c .
\]
For a mixed qubit state the focal inequality with squared Bloch length follows by convexity on the pairs and concavity of \(1-\|w\|^2\).

Suppose \(q<m\). Filter \(c\) by \((2\rho_c)^{-1/2}\). The new second marginal is maximally mixed. The first has Bloch vector \(v=w-\Gamma t/M\), and the new Pauli correlation matrix is \(\Gamma(I-tt^\top)^{-1/2}/\sqrt M\), of operator norm \(B=\sqrt{U/M}<1\). In particular
\(\|v\|\le\sqrt{q-U}+\sqrt{U(1-M)/M}\).
The filtered concurrence is \(\sqrt{x/M}\). In the concurrence-exposing basis in Sec.~\ref{app:square-measurement}, \(4|\rho_{01,10}|\le2B\), by testing the transverse block on complex vectors of norm \(\sqrt2\). Also \(16\rho_{00,00}\rho_{11,11}=(1+T'_{zz})^2-v_z^2\), with \(T'\) the filtered matrix. Therefore
\[
 0<\sqrt{x/M}\le B-\tfrac12\sqrt{[(1-B)^2-\|v\|^2]_+}.
\]
In particular \(U\ge x\). Rearrangement gives
\begin{equation}
 (\sqrt m-\sqrt U)^2\le
 [\sqrt{m(q-U)}+\sqrt{U(1-m)}]^2+4(\sqrt U-\sqrt x)^2 . \label{eof:square-neighbor}
\end{equation}
Indeed the estimate first holds with \(M\) in place of \(m\). After division by \(M\) the left side increases and the right side decreases in \(M\ge m>q\).
\subsubsection{A test for the presence of a second edge}
If \(q<1/3\), \eqref{eof:square-neighbor} implies the necessary condition
\begin{equation}
 m(1+q)\le2\sqrt{mq}+\frac{2(1-m)q^2}{1-3q}+4(\sqrt q-\sqrt x)^2 . \label{eof:square-neighbor-test}
\end{equation}
For \(m\le q\) this holds directly. Otherwise expand \eqref{eof:square-neighbor} and divide by \(2\sqrt U\). This gives
\[
 m K(U)\le\sqrt m+\sqrt{m(1-m)(q-U)}
      +2(\sqrt U-\sqrt x)^2/\sqrt U,\qquad K(U)=\frac{1-q+2U}{2\sqrt U}.
\]
The last term increases with \(U\ge x\). Convexity of \(K\) on \((0,q]\) gives
\(K(U)\ge K(q)+(1-3q)(q-U)/(4q^{3/2})\).
Maximizing the resulting linear minus quadratic expression in \(\sqrt{q-U}\) contributes at most \((1-m)q^{3/2}/(1-3q)\). Multiplication by \(2\sqrt q\) proves \eqref{eof:square-neighbor-test}.

Fix a vertex with \(Q\ge Q_-\), largest weight \(a\ge a_->2/3\), and \(Q_-\ge a_-\). Suppose it has a positive edge besides the largest one. For the weight \(x\) of any such edge,
\[
 q\le\min(1-Q_-+x,1-a_-).
\]
It suffices for exclusion to show that \eqref{eof:square-neighbor-test} fails at both
\begin{equation}
 (q,x)=(1-Q_-,0),\qquad (1-a_-,Q_--a_-). \label{eof:square-neighbor-endpoints}
\end{equation}
In fact the right side of \eqref{eof:square-neighbor-test} minus its left side increases with \(q\ge x\) at fixed \(x\), and decreases with \(x\) at fixed \(q\). This handles \(x\ge Q_--a_-\). On the first segment put \(\delta=1-Q_-\), \(z=\sqrt{\delta+x}\). The difference on the upper boundary is
\[
 L(z)=2\sqrt m\,z-m(1+z^2)+2(1-m)z^4/(1-3z^2)
        +4(z-\sqrt{z^2-\delta})^2.
\]
On the interior, \((z^3 L')'\ge0\). The first terms give \(z^2(6\sqrt m-8mz)\ge0\), the rational term has a nonnegative series, and \(g=(z-\sqrt{z^2-\delta})^2\) satisfies \(g'=-2g/\sqrt{z^2-\delta}\), \(g''\ge-3g'/z\). Thus a maximum occurs at an endpoint. For an upper exclusion test, a lower bound on \(m\) suffices because the allowed values of \(\sqrt m\) in \eqref{eof:square-neighbor-test} form an interval starting at zero.
\subsubsection{The budget from a random matching}
Orient the cut so that a vertex attaining \(m\) labels a row, called row 0. Write \(n\) for the row count. Then \(n\ge k+1\). All \(n\) rows have \(Q_i\ge m\), and \(Q_0=m\). Equation \eqref{eof:square-minimal} gives the first budget below. For the second, choose any \(b\ge1\) and define
\[
 w(a)=\min(1,\max(0,1/2+b(a-1/2))),\qquad
 c_i=d_i+w(a_i)[f(a_i)-d_i]_+.
\]
We have simultaneously
\begin{equation}
 f(Q_0)+\sum_{i\ne0}d_i\le s,\qquad \sum_i c_i\le s .\label{eof:square-matching}
\end{equation}
To see this, each row requests just one maximizing edge, with probability weight \(w(a_i)\) if \(f(a_i)>d_i\), zero otherwise. At a column receiving \(j\ge2\) positive requests their weights sum to at most \(b+(1-b)j/2\le1\), since \(\sum a_i\le1\) there by monogamy. With one positive request clipping suffices. Sample at most one request per column with the indicated probabilities. No row made more than one request, so this is a matching. For each realization first remove the unmatched rows at costs \(d_i\), then apply the two-qubit-factor inequality of Ref.~\cite{DongStrongEOF} on the selected edges. Averaging gives \eqref{eof:square-matching}.

\subsubsection{An affine estimate independent of the system size}
Distinguish \(j=0\) for \(n=k+1\), and \(j=1\) for \(n\ge k+2\). For each case seek numbers \(\lambda\ge\mu\ge0\) and upper bounds
\[
 \begin{split}
 y_i-(\lambda-\mu)d_i-\mu c_i&\le B\quad (i\ne0),\\
 y_0-(\lambda-\mu)f(Q_0)-\mu c_0&\le B_0 .
 \end{split}
\]
Multiplying \eqref{eof:square-matching} by \(\lambda-\mu,\mu\) gives \(Y\le\lambda s+(n-1)B+B_0\). It therefore suffices to verify
\begin{equation}
 \begin{gathered}
 B\le 1-\lambda,\qquad B\le0\ \text{when }j=1,\\
 (2+j)B+B_0+2(\lambda-1)+\lambda r-r^2\le0. \label{eof:square-affine}
 \end{gathered}
\end{equation}
Indeed \((n-1)B\le(k+j)B\) in either case, and the remaining term \((k-2)(\lambda-1+B)\) is nonpositive. In particular no upper cutoff on \(k\) or on \(n\) is needed.
\subsubsection{Interval tests of the affine estimate}
The certificate bisects the closed rectangle \(.13\le r\le1,\ 0\le m\le1\). Each of its 227 leaves gives two sets of \(b,\lambda,\mu\), one for each \(j\). To verify \eqref{eof:square-affine}, maximize \(\lambda r-r^2\) by clipping \(\lambda/2\) to the current interval, and compute \(B,B_0\) as follows.

For one row, partition the domain of \(a,Q\), where \(a\le Q\le1\), \(Q\ge m_-\) and additionally \(Q\le m_+\) on row 0. Here \(m_-,m_+\) enclose \(m\). Since \(200F(.01)<.13\), no \(a\le.01\) survives \eqref{eof:square-minimal}, by \(y\le100QF(.01)\le200d F(.01)\). On each box take upper endpoints in
\[
 y\le \lfloor Q/a\rfloor F(a)+F(Q-a\lfloor Q/a\rfloor)
\]
and lower endpoints for \(d,f(Q),c\). This is valid because convex allocation increases with cap and total, and \(d+w(e-d)_+\) increases with \(d,e,w\) on the allowed domain.

If \(a>1/2\), the edge is largest also at its opposite endpoint. Put \(u=Q-a\), \(v=Q'-a\) at the opposite endpoint, \(d'=\max(H(a),D(Q'))\). Minimality requires
\[
 \begin{aligned}
 F(a)+F(v)&>\nu_r(d'),\\
 y+F(v)&>\nu_r\big(\max\{f(a),d+D(v),d'+D(u)\}\big).
 \end{aligned}
\]
Indeed the two endpoints can be deleted in either order or by Ref.~\cite{DongStrongEOF}. At least one arm is positive. Apply \eqref{eof:square-neighbor-endpoints} to a positive arm when possible. Subdivide \(v\in[0,1-a]\) as needed, retaining unresolved intervals. For a lower bound on \(\nu_r\), use the lower endpoint of its argument, add its integer part and clip its fractional part into the \(r\)-interval as in the preceding one-qubit test.

For each of the two row types a priority queue bisects a box with the largest upper bound on its affine expression. At every stage that maximum remains a rigorous upper bound on all admissible rows. If either type is impossible the box is excluded. Otherwise the integer tests \eqref{eof:square-affine} pass on every leaf, covering \(2{,}335{,}934\) row nodes on replay. This contradicts \(Y>G(s)\) and completes the proof. 
\subsection{Interval verification and sharpness}\label{app:square-verification}
\begin{center}
\begin{tabular}{lll}
\hline
Range & Check & Coverage\\ \hline
\(0<s\le1\) & Elasticity and \eqref{eof:square-low-test} & 5 bands plus analytic limit\\
\(k\ge1,\ r\le.13\) & \(y\le.86d\) & all admissible rows\\
\(k=1\), a side of size at least 3 & \eqref{eof:square-one-first}--\eqref{eof:square-one-second} & 274 fractional bands\\
Four qubits, \(2|2\) & Sec.~\ref{app:square-four} & 36 closed intervals plus endpoints\\
\(k\ge2,\ r\ge.13\) & \eqref{eof:square-affine} & 227 outer boxes, both sizes\\ \hline
\end{tabular}
\end{center}
All interval endpoints and terminating decimals in these checks are exact rationals. The interval tests verify the scalar inequalities on the indicated closed domains.

For logarithms the programs reduce by powers of two to \([1,2]\), then use the positive series for \(2\operatorname{arctanh}((x-1)/(x+1))\) and a geometric bound for its remainder. For the vertex checks below two ebits the entropy and inverse lookups enclose a grid of step \(1/20000\) and round outwards. The four-qubit checks use fractions and directed rounding at \(10^{-16}\).

The many-row certificate uses a table at multiples of \(10^{-6}\), with logarithm scale \(10^9\) and outer scale \(10^8\). Square-root guesses are corrected by integer comparisons. The floating-point search for the slopes is separate from verifying the supplied tree. Acceptance uses directed integer bounds throughout. The subdivisions and arithmetic checks are available in Ref.~\cite{EOFIntervalCertificates2026}.

For \(\alpha\ge2\), apply Lemma~\ref{eof:allocation} with
\(\varphi(z)=z^{\alpha/2}\) to \(z_{ij}=e_{ij}^2\). If \(s=k+r\) with
\(k=\lfloor s\rfloor\) and \(0\le r<1\), then \(\sum z_{ij}\le k+r^2\).
The resulting envelope is increasing in the total, and thus
\(Y_\alpha\le k+r^\alpha\).
At each allowed \(s\), a tensor product of \(k\) cross-cut Bell pairs,
one pure cross-cut pair of EOF \(r\) when \(r>0\), and product spectators
attains the bound.
\endgroup

\begingroup
\readingcolor
\fontsize{10.95}{12.1}\selectfont
\begingroup
\eofnewcolor
\section{Sharp bound for states prepared from independent pairs}
\label{app:orbit-proof}
\endgroup

\begin{proof}
Take $A=\{A_1,\ldots,A_m\}$ and $B=\{B_1,\ldots,B_{n_B}\}$,
with $1\le m\le n_B$. The paired reference state is
\begin{equation}
 \sigma=
 \left(\bigotimes_{i=1}^{m}\sigma_{A_iB_i}\right)
 \otimes\sigma_{\mathrm{rest}},
 \label{app:orbit-reference}
\end{equation}
where the two-qubit factors $\sigma_{A_iB_i}$ and the state
$\sigma_{\mathrm{rest}}$ of the unpaired qubits of $B$ may be mixed.
When $n_B=m$, omit $\sigma_{\mathrm{rest}}$.
Let $\rho=U\sigma U^\dagger$ for a unitary $U$
acting on one entire block. Write $\mathcal E=\Eform(\rho_{A\mid B})$ and
$Y_\alpha(\rho)=\sum_{i,j}\Eform(\rho_{A_iB_j})^\alpha$.
For $s\in[0,m]$, the boundary function is
$G^{(\alpha)}(s)=\lfloor s\rfloor+(s-\lfloor s\rfloor)^\alpha$.
Write
\begin{equation}
 e_i=\Eform(\sigma_{A_iB_i}),
 \qquad 0\le e_i\le1.
 \label{eof:reference-entropies}
\end{equation}
Equation~(4) of Ref.~\cite{DongStrongEOF} gives EOF additivity
for the tensor product of a two-qubit state with an arbitrary
finite-dimensional bipartite state. Apply it successively to the pair
factors. Appending or discarding $\sigma_{\mathrm{rest}}$ is a local
operation on $B$, and $U$ is local across $A\mid B$. Thus
\begin{equation}
 {\Eform(\rho_{A\mid B})}={\Eform(\sigma_{A\mid B})}=\sum_{i=1}^{m}e_i.
 \label{eof:E-sum}
\end{equation}

\begingroup
\readingcolor
Applying Theorem~\ref{eof:focal-theorem} with $A_i$ as focal
qubit and retaining only cross-system pairs gives
\begin{equation}
 \sum_{j=1}^{n_B}{\Eform(\rho_{A_iB_j})}^{\alpha}
 \le{\Eform(\rho_{A_i\mid\overline{A_i}})}^{\alpha}
 ,\qquad\alpha\ge\alpha_{\mathrm W},
 \label{eof:monogamy}
\end{equation}
where $\overline{A_i}$ contains all other qubits.
Interchanging the blocks gives the corresponding
relation with $B_j$ as focal qubit.
\par
\endgroup

First take $U=I_A\otimes U_B$. Across the focal cut
$A_i\mid\overline{A_i}$, every reference factor except
$\sigma_{A_iB_i}$ lies entirely on the complementary side and can be
locally appended or discarded. The initial EOF across this cut is
therefore $e_i$. The unitary $U_B$ acts on the complementary side as
well, so $\Eform(\rho_{A_i\mid\overline{A_i}})=e_i$.
Equation~\eqref{eof:monogamy} now yields
\begin{equation}
 \sum_{j=1}^{n_B}
 {\Eform(\rho_{A_iB_j})}^\alpha
 \le e_i^\alpha.
 \label{eof:row-bound}
\end{equation}
Summing over $i$ gives
\begin{equation}
 Y_\alpha(\rho)\le\sum_{i=1}^{m}e_i^\alpha.
 \label{eof:orbit-bound}
\end{equation}
This argument includes arbitrary coupling of the paired and remaining
qubits by $U_B$.

Next take $U=U_A\otimes I_B$. For each $j\le m$, all
reference factors except $\sigma_{A_jB_j}$ lie on the complementary
side of $B_j\mid\overline{B_j}$, where $U_A$ also acts. Hence
$\Eform(\rho_{B_j\mid\overline{B_j}})=e_j$. Taking $B_j$ as the
focal qubit gives
\begin{equation}
 \sum_{i=1}^{m}
 {\Eform(\rho_{A_iB_j})}^\alpha
 \le e_j^\alpha,\qquad j\le m.
 \label{eof:column-bound}
\end{equation}
Moreover, the full state still factors as
\begin{equation}
 \rho=\rho_{A B_1\cdots B_m}\otimes\sigma_{\mathrm{rest}}.
 \label{eof:spectator-factor}
\end{equation}
Thus, for every $i$ and every $j>m$,
\begin{equation}
 \rho_{A_iB_j}=\rho_{A_i}\otimes\rho_{B_j},
 \qquad {\Eform(\rho_{A_iB_j})}=0.
 \label{eof:spectator-zero}
\end{equation}
Summing Eq.~\eqref{eof:column-bound} therefore also proves
Eq.~\eqref{eof:orbit-bound}.
The unpaired qubits may be correlated with one another.

Combining Eq.~\eqref{eof:orbit-bound}, Eq.~\eqref{eof:E-sum}, and
Lemma~\ref{eof:allocation},
applied to $\varphi(z)=z^\alpha$, proves
$Y_\alpha(\rho)\le G^{(\alpha)}({\Eform(\rho_{A\mid B})})$.

{For $k=\lfloor{\Eform(\rho_{A\mid B})}\rfloor$
and $r={\Eform(\rho_{A\mid B})}-k$, attainability follows by taking a
paired product with pairwise EOF values $1,\ldots,1,r,0,\ldots,0$
and the identity unitary. When $0<r<1$, the factor of EOF $r$
may itself be mixed: mixtures of two Bell states with weights
$(1+c)/2$ and $(1-c)/2$ have concurrence $c$, so their EOF $f(c^2)$
covers the entire interval as $c$ varies from zero to one.
At ${\Eform(\rho_{A\mid B})}=m$, all $m$
pairs are Bell pairs.}

{For $n\ge3$, the larger side has at least two qubits.
Place the state in Eq.~\eqref{eof:focal-test-state} on $A_1B_1B_2$,
with $A_1$ as the focal qubit, and take product spectators.
This state is obtained from a Bell pair on $A_1B_1$ and product
spectators by a unitary on $B$, which maps the two Bell-pair branches
on $B$ to the two orthogonal Schmidt vectors of the target state.
At $\Eform(\rho_{A\mid B})=1$, the resulting sum is $2f(1/2)^\alpha$ and the
boundary is one. Hence \eofnew{Eq.~\eqref{eof:uniform-bound}} requires
$\alpha\ge \alpha_{\mathrm W}$.}
\end{proof}
\endgroup

\newpage
\begingroup
\fontsize{10.95}{11.7}\selectfont
\begingroup
\eofnewcolor
\section{Bounds and stability for Schmidt rank at most two}
\label{app:multiqubit-extensions}
\endgroup

\subsection{Schmidt rank at most two}
\label{app:rank-two}
A pure state of Schmidt rank at most two across \(A|B\) is obtained from
\(\lvert\phi_\lambda\rangle
=\sqrt{\lambda}\lvert00\rangle+\sqrt{1-\lambda}\lvert11\rangle\)
by isometries \(V_A\) and \(V_B\) from one logical qubit to each
register. The isometries map the logical basis to the respective
Schmidt vectors. In particular \(\mathcal E=h(\lambda)\le1\).

Let \(\Lambda_i\) and \(\Gamma_j\) be the qubit channels that apply
\(V_A\) or \(V_B\) and retain only \(A_i\) or \(B_j\), respectively.
The cross-pair state is the output of \(\Lambda_i\otimes\Gamma_j\)
on \(\lvert\phi_\lambda\rangle\). For each channel let \(a_i\) or
\(b_j\) denote the concurrence of the state obtained by sending
half of a Bell pair through it. The two-sided concurrence
factorization bound~\cite{Konrad2008} gives
\[
 \mathcal C_{A_iB_j}\le 2\sqrt{\lambda(1-\lambda)}\,a_i b_j .
\]
The state obtained by applying \(V_A\) to half of a Bell pair is
pure, with a maximally mixed reference qubit. Multiqubit CKW
focused on that reference gives \(\sum_i a_i^2\le1\).
Applying the same argument to \(V_B\) gives \(\sum_j b_j^2\le1\).
Consequently,
\[
 \sum_{i,j}\mathcal C_{A_iB_j}^2
 \le4\lambda(1-\lambda)
       \left(\sum_i a_i^2\right)\left(\sum_j b_j^2\right)
 \le4\lambda(1-\lambda)\le1 .
\]
{Equation~\eqref{eof:optimal-scalar-superadditivity}} and monotonicity then yield
\(Y_\alpha\le f(4\lambda(1-\lambda))^\alpha=\mathcal E^\alpha\)
for every {\(\alpha\ge \alpha_{\mathrm W}\)}.

\begingroup
\subsection{Stability for Schmidt rank at most two}
\label{app:rank-two-stability}
For a pure state \(|\psi\rangle\) of Schmidt rank at most two across
\(A\mid B\), let \(\mathcal M\) consist of pure states separable across
the cut and states of the form
\[
 |\chi\rangle_{A_iB_j}\otimes |a\rangle_{A\setminus A_i}
 \otimes |b\rangle_{B\setminus B_j}.
\]
The distance to this set is
\(D(\psi)=\min_{\phi\in\mathcal M}\sqrt{1-|\langle\psi|\phi\rangle|^2}\).
For \(\alpha>\alpha_{\mathrm W}\), put
\(\gamma_\alpha=1-2^{1-\alpha/\alpha_{\mathrm W}}>0\). Then
\begin{equation}
 \mathcal E^\alpha D(\psi)^2
 \le \frac{2\ln 2}{\alpha_{\mathrm W}\gamma_\alpha}
      \bigl(\mathcal E^\alpha-Y_\alpha\bigr).
 \label{eof:rank-two-stability}
\end{equation}
In particular, at fixed positive \(\mathcal E\), the distance to
\(\mathcal M\) is controlled by the deficit from the sharp boundary.

\begin{proof}
It suffices to consider \(\mathcal E>0\). With the Schmidt weights and
channel concurrences of Sec.~\ref{app:rank-two}, write
\(U=4\lambda(1-\lambda)\), \(t_{ij}=\mathcal C_{A_iB_j}^2\),
\(F=f^{\alpha_{\mathrm W}}\), and \(\beta=\alpha/\alpha_{\mathrm W}\).
Set \(z_{ij}=F(t_{ij})/F(U)\) and relabel the qubits so that
\(u=z_{11}=\max_{ij}z_{ij}\). The rank-two bound at \(\alpha_{\mathrm W}\)
gives \(\sum_{ij}z_{ij}\le1\), and
\(Y_\alpha/\mathcal E^\alpha=\sum_{ij}z_{ij}^{\beta}\).

If \(u\le1/2\), then \(\sum_{ij}z_{ij}^{\beta}\le2^{1-\beta}\), so
the relative deficit is at least \(\gamma_\alpha\). Also
\(D(\psi)^2\le1/2\) because the squared overlap with the leading
Schmidt product vector is at least \(1/2\).

If \(u>1/2\), put \(x=t_{11}/U\). The monotonicity of
\(f(sx)/f(s)\) in \(s\) from Sec.~\ref{app:focal-scalar} gives
\(u\le F(x)\), so \(x>1/2\). The same section establishes
concavity of \(F\) on \([1/2,1]\). Its tangent at one gives
\[
 1-u\ge c_0(1-x),\qquad
 c_0=F'(1^-)=\frac{\alpha_{\mathrm W}}{2\ln 2}\le1,
\]
where the last inequality follows from the secant between \(1/2\)
and one. The remaining \(z_{ij}\) sum to at most \(1-u\), so
\[
 1-\frac{Y_\alpha}{\mathcal E^\alpha}
 \ge 1-u^\beta-(1-u)^\beta
 \ge 2\gamma_\alpha(1-u)
 \ge 2\gamma_\alpha c_0(1-x).
\]
The second inequality is the chord bound for the concave function
\(1-u^\beta-(1-u)^\beta\) on \([1/2,1]\).

To control the distance, the concurrence factorization bound gives
\(a_1^2b_1^2\ge x\). For a two-qubit density operator \(\sigma\),
Wootters' formula implies
\(\mathcal C(\sigma)\le\|\sqrt{\sigma}\sqrt{\widetilde{\sigma}}\|_\infty
\le\lambda_{\max}(\sigma)\), since spin flip preserves the spectrum.
In the pure state obtained by applying \(V_A\) to half of a Bell
pair, the reduced state of \(A\setminus A_1\) therefore has an
eigenvector of weight at least \(a_1\). The analogous eigenvector on
\(B\setminus B_1\) has weight at least \(b_1\).
On the logical inputs of \(|\psi\rangle\), each one-qubit reduced
state is bounded above by twice \(I_2/2\). Positivity of the reduced
channels implies that projecting the two spectator registers onto
these vectors has respective failure probabilities at most
\(2(1-a_1)\) and \(2(1-b_1)\). The joint projections commute. The
normalized state on success belongs to \(\mathcal M\), and its squared
overlap with \(|\psi\rangle\) is the joint success probability. Thus
\[
 D(\psi)^2
 \le 2(1-a_1)+2(1-b_1)
 \le 4(1-x^{1/4})
 \le 2(1-x).
\]
Here the middle step uses \(a_1+b_1\ge2\sqrt{a_1b_1}\) and the last
uses \(1+x^{1/4}+x^{1/2}+x^{3/4}\ge2\) for \(x\ge1/2\).
Combining the bounds in both cases proves
Eq.~\eqref{eof:rank-two-stability}.
\end{proof}

The quadratic dependence on distance and the divergence of the
coefficient as \(\alpha\downarrow\alpha_{\mathrm W}\) can be seen
already on the \(1|2\) cut. For \(0<\epsilon\le1/2\), take
\[
 |\psi_\epsilon\rangle
 =\frac{|000\rangle+\sqrt{1-\epsilon}|110\rangle
                  +\sqrt{\epsilon}|101\rangle}{\sqrt2},
\]
with the first qubit on \(A\). Its global EOF is one and the two
cross-pair squared concurrences are \(1-\epsilon\) and \(\epsilon\).
The marginals of the qubits left outside these two pairs have maximal
eigenvalues \(1-\epsilon/2\) and \((1+\epsilon)/2\), respectively.
A state separable across the cut has squared overlap at most \(1/2\).
The largest squared overlap with \(\mathcal M\) is therefore
\(1-\epsilon/2\), giving \(D(\psi_\epsilon)^2=\epsilon/2\).
For fixed \(\alpha>\alpha_{\mathrm W}\), the deficit is
\(\alpha\epsilon/(2\ln2)+o(\epsilon)\), which rules out a uniform
bound with a power of \(D\) smaller than two. At \(\epsilon=1/2\),
the deficit equals \(\gamma_\alpha\) and \(D^2=1/4\), so any
uniform coefficient of the deficit is at least
\(1/(4\gamma_\alpha)\). At \(\alpha=\alpha_{\mathrm W}\) the same
state attains the boundary with \(D^2=1/4\).
\endgroup
\endgroup

\end{document}